\documentclass[11pt,a4paper]{article}
\usepackage{jheppub}

\usepackage{multirow, graphicx,amssymb,url,mathrsfs,amsmath}
\usepackage{wrapfig,boxedminipage,setspace,subfigure,epsfig}
\usepackage{amsxtra,amstext,latexsym,amsfonts}
\usepackage{color,eucal}
\usepackage[dvipsnames]{xcolor}
\usepackage{float}
\usepackage{slashed,comment}
\usepackage{mathtools}
\usepackage{indentfirst}
\usepackage{graphicx}
\usepackage{grffile} 

\usepackage{array} 
\usepackage[section]{placeins}

\makeatletter

\renewcommand{\maketag@@@}[1]{\hbox{\m@th\normalsize\normalfont#1}}%

\makeatother

\title{Hidden First-Order Quantum Phase Transition and Discrete Scale Invariance in a Holographic Weyl Semimetal
}

\author[a,b]{Xuanting Ji,}
\author[b]{Wen-Peng Li,}
\author[c]{Wen-Bin Pan,}
\author[a]{Ya-Wen Sun}

\emailAdd{jixuanting@cau.edu.cn}
\emailAdd{liwenpengsci@cau.edu.cn}
\emailAdd{panwb@buct.edu.cn}
\emailAdd{yawen.sun@ucas.ac.cn}

\affiliation[a]{School of Physical Sciences, University of Chinese Academy of Sciences, Beijing 100049, China}
\affiliation[b]{Department of Applied Physics, College of Science, China Agricultural University, Beijing 100083, China}
\affiliation[c]{College of Mathematics and Physics, Beijing University of Chemical Technology, Beijing 100029, China}

\abstract{
We revisit the holographic Weyl semimetal over a broad range of bulk couplings to understand how strong interactions affect the nature of topological phase transitions. We find both continuous and first-order quantum topological phase transitions and relate their occurrence to the RG spectrum of the critical Lifshitz solution. Continuous transitions are found in the regime with real RG eigenvalues, while complex relevant eigenvalues give rise to discrete scale invariance and multiple solutions at identical boundary sources. Energy competition between these solutions leads to first-order transitions. The Lifshitz geometry and its RG spectrum determine the scaling hierarchies of thermodynamic and transport quantities. The zero-temperature first-order transition extends to finite temperature and terminates at a critical endpoint in the phase diagram. Additional cusps appear on subdominant branches at low temperatures, with their characteristic temperatures following the discrete scaling predicted by the zero-temperature RG spectrum. Our results show how IR criticality shapes the nature of topological phase transitions and controls the characteristic scales of competing states even in the absence of a continuous quantum phase transition.
}

\arxivnumber{}

\begin{document}
 \maketitle
\flushbottom

\section{Introduction}

\noindent Weyl semimetals provide a natural setting for investigating how strong interactions affect the nature of topological quantum phase transitions.
Their topological properties originate from Weyl nodes in momentum space and manifest themselves in surface Fermi arcs and anomalous transport~\cite{Wan2011,BurkovBalents2011,Yang2011}.
At weak coupling, a transition to a topologically trivial phase can occur through the continuous motion and eventual annihilation of Weyl nodes of opposite chirality.
Since the experimental discovery of Weyl semimetals~\cite{Xu2015,Lv2015}, the study of Weyl physics has extended to strongly correlated electron systems, notably Weyl--Kondo semimetals~\cite{Lai2018,Dzsaber2017}.
In one such material, the continuous suppression of the spontaneous Hall response by a magnetic field provides evidence that Weyl nodes can annihilate while the underlying strong correlations persist~\cite{Dzsaber2022Topology}.

Strong interactions can change the nature of such transitions. Studies of interacting Weyl fermions have revealed both continuous and first-order transitions \cite{Roy2017}. A particularly interesting result is that pairs of Weyl nodes can disappear discontinuously while their separation in momentum space is still finite \cite{Crippa2020}. In this case the ground state changes discontinuously from a state with Weyl nodes to one without them. The possibility that a first-order transition replaces a continuous quantum phase transition also arises in other strongly correlated systems, such as itinerant quantum ferromagnets \cite{BelitzKirkpatrickVojta1999}. In the case of Weyl semimetals, it is interesting to understand what determines whether the ground state evolves continuously through a quantum critical point or changes discontinuously between states with different topological properties, and how these possibilities are related to the low-energy physics of the system.

Holographic duality provides a useful approach to the study of these questions at strong coupling \cite{Zaanen2015,HartnollLucasSachdev2018,LandsteinerLiuSun2020}. An attractive feature of holography is that one can study the evolution of the system from the UV to the IR, as well as the thermodynamics and transport properties of the resulting states, within the same framework. The holographic Weyl semimetal constructed in \cite{LandsteinerLiu2016,Landsteiner2016} provides an example of a topological transition between two gapless states. In the fully backreacted model of \cite{Landsteiner2016}, the anomalous Hall conductivity is determined by the IR value of the axial gauge field, and the two phases are characterized by different AdS geometries in the IR. An anisotropic Lifshitz geometry describes the critical solution. The study in \cite{Copetti2017} further established the existence of the Lifshitz critical solution over a broad range of model parameters. These constructions have led to extensive studies of the physics of holographic topological semimetals.%
\footnote{Generalizations include nodal-line, Weyl-$\mathbb{Z}_2$, multi-Weyl and Dirac semimetals and systems with coexisting topological phases \cite{LiuSun2018Nodal,LiuWu2021,Ji2021WeylZ2,ChuJiSun2024,Juricic2020,Kiczek2021Z2Dirac,Bahamondes2024}. See also studies of transport and surface responses \cite{Landsteiner2015Magneto,JimenezAlba2015,SunYang2016,Landsteiner2016Odd,JiLiuWu2019,Ahn2024CMW,Ammon2017Surface,Rodgers2021Nodal}, topological invariants \cite{LiuSun2018Invariants,ChenJiSun2025Z2,ChenJiSun2025Coexist}, entanglement and bulk geometry \cite{BaggioliGiataganas2021, BaggioliLiuWu2023, GaoLiuLyu2023, ChenJiSun2026Nodal,ChenEtAl2026Weyl, Chen:2026rew, Chen:2026flr}, and effective field theories \cite{JiSun2024EFT}.}

The existence of a Lifshitz critical solution provides a starting point for a further exploration of the phase structure. Near this solution, the RG flows of the two semimetals can exhibit approximate Lifshitz scaling over a wide range of energy scales before reaching their respective IR geometries. The relevant perturbations of the Lifshitz geometry govern the departure from this scaling regime toward the IR. A qualitative change in these perturbations may therefore change the organization of the nearby solutions even when the types of IR geometries remain the same. To determine the thermodynamic nature of the transition, one needs to understand whether these solutions can compete at identical UV sources. In a number of holographic systems, complex scaling exponents have been found to give rise to self-similar structures and competing solutions \cite{Mateos2006,Mateos2007,FilevJohnson2008,KiritsisNittiPreau2020}. First-order transitions have also been realized in holographic models of the Weyl semimetal to insulator transition \cite{LiuZhao2018,Fadafan2021}, with the study of the D3/D7 system in \cite{Fadafan2021} relating the discontinuous transition to discrete scale invariance (DSI) near the critical embedding. Building on the coupling-dependent critical solutions studied in \cite{Copetti2017}, we examine the IR geometries and the full Lifshitz RG spectrum across the $(q,\lambda)$ parameter space of the fully backreacted model at fixed scalar mass. We then investigate the structure of the near-critical solutions and its consequences for the phase diagram at zero and finite temperature.

In this work we vary the scalar axial charge $q$ and the quartic scalar coupling $\lambda$. We find four regions with qualitatively different IR structures or Lifshitz RG spectra. In one of these regions, a pair of relevant RG eigenvalues of the Lifshitz fixed point becomes complex. The resulting oscillatory RG flows give rise to a self-similar hierarchy of solutions at zero temperature, including multiple regular solutions at identical UV sources. The Lifshitz geometry and its RG spectrum determine the discrete scaling relations for the crossover energy scales, boundary sources and responses, reduced energies, and anomalous Hall conductivities on the topological branch. Energy competition in this hierarchy can lead to first-order transitions between the two gapless semimetals, with discontinuities in the scalar response and anomalous Hall conductivity. The transition strength depends strongly on the couplings: we find an extremely weak first-order transition in the original model. We also find continuous transitions in the region with both AdS IR geometries and a real Lifshitz RG spectrum.

At finite temperature, we find a first-order transition line terminating at a critical endpoint. The full solution space contains additional cusps at lower temperatures, with successive temperature ratios in good agreement with the prediction from the zero-temperature complex RG eigenvalues. The Lifshitz fixed point thus organizes the near-critical solutions and their thermal extensions even when the equilibrium transition is first order.

The paper is organized as follows. In section~\ref{sec:model}, we review the holographic Weyl semimetal. Sections~\ref{sec:RG} and~\ref{sec:DSI} are devoted to the IR geometries, RG spectrum and the emergence of DSI. In sections~\ref{sec:zeroT} and~\ref{sec:finiteT}, we study the zero- and finite-temperature phase structures, respectively. We conclude in section~\ref{sec:discussion}.

\section{A review of the holographic Weyl semimetal}\label{sec:model}

\noindent  {To understand the physical ingredients of the model, let us first consider the weakly coupled field theory that motivates its holographic construction. 
A simple effective Lagrangian for a pair of Weyl fermions is \cite{ColladayKostelecky1998}
\begin{equation}
 \mathcal{L}=\bar{\Psi}\left(i\gamma^\mu\partial_\mu-M-\gamma_5\gamma^z b\right)\Psi,
 \label{eq:weak_coupling_model}
\end{equation}
where the axial vector is taken to be along the $z$ direction. The time-reversal-breaking parameter $b$ separates the two Weyl nodes in momentum space, while the mass term $M$ couples the fermions of opposite chirality. For $0\leq M<b$, the two Weyl nodes are located at $k_z=\pm\sqrt{b^2-M^2}$. They approach each other as $M/b$ increases and annihilate at $M/b=1$, beyond which the system is gapped. The competition between the mass deformation and the axial vector can also be understood in terms of the low-energy effective axial vector $b_{\rm eff}=\sqrt{b^2-M^2}$ in the Weyl semimetal phase, which determines the anomalous Hall conductivity and vanishes on the trivial side of the transition. This provides the physical motivation for introducing these two deformations in the holographic model. At strong coupling the two deformations compete along the holographic RG flow, and the effective axial vector is determined by the IR behavior of the bulk gauge field \cite{Landsteiner2016}.

The holographic model consists of five-dimensional Einstein gravity coupled to two $U(1)$ gauge fields and a complex scalar field. The bulk action is \cite{Landsteiner2016}
\begin{equation}
 \begin{aligned}
  S_{\mathrm{bulk}}=\int d^5x\,\sqrt{-g}\,
  \biggl[&\frac{1}{2\kappa^2}\left(R+\frac{12}{L^2}\right)
  -\frac14F^2-\frac14F_5^2-|D\Phi|^2-m^2|\Phi|^2
  -\frac{\lambda}{2}|\Phi|^4\\
  &+\frac{\alpha}{3}\epsilon^{\mu\nu\rho\sigma\tau}A_\mu
  \bigl(F^5_{\nu\rho}F^5_{\sigma\tau}
  +3F_{\nu\rho}F_{\sigma\tau}\bigr)
  \biggr].
 \end{aligned}
 \label{eq:bulk_action}
\end{equation}
Here $L$ is the AdS radius and $\kappa$ is the gravitational coupling. The gauge fields $V_\mu$ and $A_\mu$, with field strengths $F=dV$ and $F_5=dA$, are dual to the electromagnetic and axial currents, respectively. The axial anomaly is implemented by the Chern--Simons term with coupling $\alpha$, whose form preserves the electromagnetic gauge symmetry. The scalar field is charged under the axial $U(1)$, with covariant derivative $D_\mu=\partial_\mu-iqA_\mu$, and its source introduces an explicit breaking of the axial symmetry. We set $L=2\kappa^2=1$. 
The bulk scalar mass is taken to be $m^2=-3$, such that the dual scalar operator has scaling dimension $\Delta=3$ in the standard quantization, matching the canonical dimension of the fermion bilinear $\bar{\Psi}\Psi$ in four spacetime dimensions.
The scalar source therefore has mass dimension one, identical to that of the axial source.}

 {In the original formulation \cite{Landsteiner2016}, static and spatially homogeneous backgrounds are described by the ansatz}
\begin{equation}
	\begin{aligned}
		ds^2=&-u(r)dt^2+\frac{dr^2}{u(r)}
		+f(r)(dx^2+dy^2)+h(r)dz^2,\\
		A=&A_z(r)dz,\qquad
		\Phi=\phi(r),\qquad V=0.
	\end{aligned}
	\label{eq:ansatz}
\end{equation}
At zero temperature, the Lorentz symmetry in the $(t,x,y)$ directions allows us to set $f(r)=u(r)$. We require the geometry to be asymptotically AdS$_5$, with $u/r^2,f/r^2,h/r^2\to1$ as $r\to\infty$, and impose the UV boundary conditions
\begin{equation}
	\lim_{r\to\infty}r\phi(r)=M,\qquad
	\lim_{r\to\infty}A_z(r)=b.
	\label{eq:UV_sources}
\end{equation}
The sources $M$ and $b$ play the roles of the mass deformation and the axial vector in Eq.~\eqref{eq:weak_coupling_model}, respectively.
We take $M\geq0$ and $b>0$ and use the scaling symmetry to characterize the zero-temperature solutions by the dimensionless ratio
\begin{equation}
 g\equiv\frac{M}{b}.
\end{equation}

 {The competition between the two deformations is encoded in the coupled equations of motion for $\phi$ and $A_z$. The axial field contributes a positive term $q^2A_z^2/h$ to the effective mass squared of the scalar, while a nonzero scalar field gives the axial field an effective mass squared $2q^2\phi^2$. Thus a large axial field tends to suppress the scalar field, whereas the growth of the scalar field screens the axial field along the RG flow. The charge $q$ controls this mutual coupling and the quartic coupling $\lambda$ controls the scalar potential, including the value of the scalar at its nonzero minimum. We will see that varying these two couplings can qualitatively change the structure of the RG flows. The Chern--Simons coupling $\alpha$ does not enter the background equations for the ansatz~\eqref{eq:ansatz}, but it determines the normalization of the anomalous Hall response.

Three classes of zero-temperature solutions with different IR asymptotics were obtained in \cite{Landsteiner2016}:
\begin{itemize}
 \item \textit{Topologically nontrivial phase.} The IR geometry at $r\to0$ is AdS$_5$ with the same radius as in the UV. The scalar field vanishes in the IR, and the axial gauge field flows to a nonzero constant, $A_z(0)\neq0$.
 \item \textit{Topologically trivial phase.} The scalar field approaches the nonzero minimum of its potential, $\phi(0)=\sqrt{3/\lambda}$, and the axial gauge field vanishes, $A_z(0)=0$. The IR geometry is again AdS$_5$, now with a smaller AdS radius $L_{\rm IR}=(1+3/(8\lambda))^{-1/2}$.
 \item \textit{Lifshitz-like solution.} Both matter fields contribute to the stress tensor in the IR and support an anisotropic scaling geometry of the form
 \begin{equation}
  u(r)=u_0r^2,\qquad h(r)=h_0r^{2\beta},\qquad
  A_z(r)=a_0r^\beta,\qquad \phi(r)=\phi_0,
  \label{eq:Lifshitz_IR}
 \end{equation}
 with $0<\beta<1$. The geometry is invariant under the anisotropic scaling $(t,x,y)\to s(t,x,y)$, $z\to s^\beta z$ and $r\to r/s$.
\end{itemize}
The first two solutions are domain walls connecting the UV AdS geometry to their respective IR AdS geometries, implying that both phases possess gapless degrees of freedom, in contrast to the transition to an insulator in the weakly coupled model~\eqref{eq:weak_coupling_model}.
According to previous studies \cite{Landsteiner2016,Copetti2017}, as $g$ increases, the system evolves from the topological phase ($g<g_c$) to the Lifshitz critical solution ($g=g_c$) and subsequently to the trivial phase ($g>g_c$).
Near $g_c$, the RG flows of both solution families exhibit an extended region of approximate Lifshitz scaling before reaching their respective IR AdS geometries.
The critical value $g_c$ depends on the bulk couplings, and for the original choice of $q=1$ and $\lambda=0.1$, the transition was reported to be continuous with $g_c\approx 0.744$.}

The two phases are distinguished by their anomalous Hall conductivity (AHE), defined through the transverse electric response
\begin{equation}
	\mathbf{J}_{\mathrm{Hall}}
	=\sigma_{\mathrm{AHE}}\hat{\mathbf{z}}\times\mathbf{E},
	\label{eq:AHE_definition}
\end{equation}
where $\hat{\mathbf{z}}$ denotes the direction of the axial source.
The conductivity tensor is obtained from the retarded current correlators via the Kubo formula
\begin{equation}
	\sigma_{ij}=\lim_{\omega\to0}
	\frac{G^R_{J_iJ_j}(\omega,\mathbf{0})}{i\omega}.
\end{equation}
The consistent vector current dual to $V_\mu$ is given by
\begin{equation}
	J^\mu=\lim_{r\to\infty}\sqrt{-g}
	\left(F^{\mu r}
	+4\alpha\epsilon^{r\mu\nu\rho\sigma}
	A_\nu F_{\rho\sigma}\right),
	\label{eq:vector_current}
\end{equation}
where counterterm contributions irrelevant to the DC Hall conductivity have been omitted.
To compute the transverse current correlators, we introduce the vector gauge field perturbations $\delta V_{x,y}=v_{x,y}(r)e^{-i\omega t}$ at zero spatial momentum.
The combinations $v_\pm=v_x\pm iv_y$ decouple and satisfy
\begin{equation}
	\left(u\sqrt{h}\,v_\pm'\right)'
	+\left(\frac{\omega^2\sqrt{h}}{u}
	\pm8\alpha\omega A_z'\right)v_\pm=0,
	\label{eq:vector_fluctuations}
\end{equation}
where the prime denotes the derivative with respect to $r$. Imposing infalling conditions in the IR and unit normalization in the UV, the DC Hall conductivity can be obtained analytically from the small-frequency expansion of these equations and the consistent current. The result, valid at both zero and finite temperature, is \cite{Landsteiner2016}
\begin{equation}
 \sigma_{\mathrm{AHE}}=-\sigma_{xy}=8\alpha A_z(r_{\mathrm{IR}}),
 \label{eq:AHE}
\end{equation}
where $r_{\mathrm{IR}}=0$ at zero temperature and $r_{\mathrm{IR}}=r_h$ at finite temperature.
This identifies the IR value of $A_z$ with the effective axial vector that enters the anomalous Hall response. 
At zero temperature, the AHE is therefore nonzero in the topological solution and vanishes in the trivial and Lifshitz solution.

At finite temperature, the deep IR geometry is replaced by a regular black brane horizon at $r=r_h$, where $u(r_h)=0$.
The Hawking temperature is given by $T=\frac{u'(r_h)}{4\pi}$.
The solutions are then characterized by two dimensionless boundary parameters, $M/b$ and $T/b$.
In the original study \cite{Landsteiner2016}, the zero-temperature quantum phase transition was found to be replaced at finite temperature by a smooth crossover between the topological and trivial regimes.

\section{IR fixed points and holographic RG flows}\label{sec:RG}

\noindent  {The IR geometries reviewed in section~\ref{sec:model} provide a useful characterization of the topological transition. In the original model, the Lifshitz geometry connects to the UV AdS geometry through an IR-irrelevant deformation, giving the critical solution at $g=g_c$ \cite{Landsteiner2016}. The dependence of this critical solution on the bulk couplings was studied in \cite{Copetti2017}. An interesting feature of the topological and trivial solution families near this critical solution is that their RG flows exhibit approximate Lifshitz scaling over a range of energy scales before reaching their respective IR geometries. The departure from Lifshitz scaling toward the IR is governed by the relevant perturbations of the Lifshitz solution. To understand the structure of the neighboring RG flows, we therefore need to consider the full spectrum of perturbations around the Lifshitz geometry and its dependence on the bulk couplings.

We begin by casting the zero-temperature background equations into a first-order system for the holographic RG flows. This formulation enables us to determine the possible IR fixed points and the regular deformations around them for different values of $q$ and $\lambda$. We then examine the full spectrum of the Lifshitz fixed points. As we will see, varying the couplings can qualitatively change the RG flows in the vicinity of a Lifshitz solution, with important consequences for the structure of the near-critical solution families to be studied in section~\ref{sec:DSI}.}

Throughout this analysis, we consider $m^2<0$, $q>0$, and $\lambda>0$, and restrict our attention to branches with $A_z\geq0$ and $\phi\geq0$, since the equations of motion are invariant under sign reversals of these two fields.

\subsection{Autonomous formulation of the radial evolution}

\noindent To investigate the zero-temperature RG structure of the model, it is convenient to introduce the proper radial coordinate $\rho$ through $d\rho=dr/\sqrt{u(r)}$ and write $e^{2B(\rho)}=u(r)$ and $e^{2C(\rho)}=h(r)$.
The background ansatz becomes
\begin{equation}
	\begin{aligned}
		ds^2&=d\rho^2+e^{2B}(-dt^2+dx^2+dy^2)+e^{2C}dz^2,\\
		A&=A_z(\rho)\,dz,\qquad
		\Phi=\phi(\rho),\qquad V=0.
	\end{aligned}
	\label{eq:background_ansatz}
\end{equation}
 {Here and below, primes denote derivatives with respect to $\rho$.
We also introduce four phase-space variables,
\begin{equation}
	a=A_z e^{-C},\quad
	v_a=A_z'e^{-C},\quad
	p=\phi,\quad v_p=\phi',
	\label{eq:rg_variables}
\end{equation}
where $a$ and $v_a$ are the axial gauge field and its radial field strength in the orthonormal frame, respectively. Both are invariant under a constant rescaling of the $z$ coordinate. In the Lifshitz geometry~\eqref{eq:Lifshitz_IR}, $B'$, $C'$ and $\phi$ are constant and $A_z\propto e^C$, so all four variables are constant.}
In terms of these variables, the axial Maxwell and scalar equations can be recast as a first-order system\footnote{We keep $m^2$ general in the analysis of the RG flow and its fixed points, and set $m^2=-3$ in the study of the $(q,\lambda)$ parameter space and all subsequent calculations.}
\begin{equation}
	\begin{aligned}
		a'&=F_1(a, v_a, C')\equiv v_a-C'a ,\\
		v_a'&=F_2(a, v_a, p, B')\equiv 2q^2ap^2-3B'v_a,\\
		p'&=F_3(v_p)\equiv v_p,\\
		v_p'&=F_4(a, p, v_p, B', C')\equiv p(m^2+q^2a^2+\lambda p^2)
		-(3B'+C')v_p.
	\end{aligned}
	\label{eq:rg_rho}
\end{equation}

The metric derivatives $B'$ and $C'$ still appear in these equations. For the zero-temperature geometries of interest, they can be determined algebraically by using two relations following from the Einstein equations. 
First, subtracting the $z$ component from the $x$ component of the mixed-index Einstein equations and using the axial Maxwell equation, we obtain a radially conserved quantity,
\begin{equation}
	Q_A=e^{3B+C}
	\left(C'-B'+\frac12 av_a\right),
	\qquad Q_A'=0,
	\label{eq:rg_first_integral}
\end{equation}
which is the Noether charge associated with a volume-preserving anisotropic rescaling of the boundary directions.
For all three types of zero-temperature solutions introduced in section~\ref{sec:model}, $e^{3B+C}$ vanishes in the IR, while the expression in parentheses remains finite.
Thus, $Q_A$ vanishes throughout the bulk, and we have
\begin{equation}
	C'-B'+\frac12 av_a=0.
	\label{eq:rg_metric_constraint}
\end{equation}
This relation shows how the anisotropy of the metric is determined by the axial gauge field.
Second, the $\rho\rho$ component of the Einstein equations gives the radial Hamiltonian constraint,
\begin{equation}
	-24+2m^2p^2+\lambda p^4
	+2q^2a^2p^2-v_a^2-2v_p^2
	+12B'(B'+C')=0.
	\label{eq:rg_hamiltonian}
\end{equation}
Together, Eqs.~(\ref{eq:rg_metric_constraint}) and (\ref{eq:rg_hamiltonian}) determine $B'$ and $C'$ algebraically in terms of the four phase-space variables.
We choose the branch with $B'>0$ that is continuously connected to the UV AdS geometry.
With $B'$ and $C'$ eliminated, the functions $F_i$ defined in Eq.~(\ref{eq:rg_rho}) depend only on the phase-space variables $X=(a,v_a,p,v_p)$.
The metric derivatives are therefore not independent dynamical variables, and the radial evolution is fully characterized by the two pairs of phase-space variables $(a,v_a)$ and $(p,v_p)$ associated with the axial gauge field and the scalar field, respectively.

 {Since $e^B$ sets the scale of the $(t,x,y)$ directions, it is convenient to use $s=B(\rho)$ as the logarithmic RG scale. 
Increasing $s$ corresponds to evolution from the IR toward the UV.
Equation~\eqref{eq:rg_rho} becomes
\begin{equation}
	\frac{dX_i}{ds}=\frac{1}{B'(X)}F_i(X),
	\qquad
	X=(a,v_a,p,v_p),
	\qquad i=1,\ldots,4.
	\label{eq:rg_autonomous}
\end{equation}
The equations thus constitute a four-dimensional autonomous system. 
Once $X(s)$ is determined, the original fields can be reconstructed using $B=s$, $d\rho/ds=1/B'(X)$, $dC/ds=C'(X)/B'(X)$, and $A_z=ae^C$, together with the normalization of the metric in the UV.

In this description, each bulk solution is represented by a trajectory in the phase space of $X$.
The fixed points and invariant trajectories of Eq.~\eqref{eq:rg_autonomous} characterize the possible asymptotic geometries, while their linearized deformations govern the nearby RG flows.
In the next subsection, we identify these fixed points and invariant trajectories.}

\subsection{IR fixed points and their deformations}

\noindent  {To identify the possible solution families for given bulk couplings, we need to characterize the IR scaling geometries and their regular deformations that allow the RG flows to reach the UV AdS geometry.
Having formulated the radial evolution as an autonomous dynamical system, we now identify its fixed points and invariant trajectories and analyze the linearized deformations around them.

We first introduce the general formalism for studying the deformations. For a reference solution $X_0(s)$, the linearized RG equation for a perturbation $\delta X(s)$ is
\begin{equation}
	\frac{d\delta X}{ds}=J(s)\delta X,
	\qquad
	J_{ij}(s)=
	\left.
	\frac{\partial}{\partial X_j}
	\left(\frac{F_i(X)}{B'(X)}\right)
	\right|_{X=X_0(s)}.
	\label{eq:rg_linearization}
\end{equation}
For a fixed point $X_0(s)=X_*$ of Eq.~\eqref{eq:rg_autonomous}, we have
\begin{equation}
	F_i(X_*)=0,\qquad i=1,\ldots,4.
	\label{eq:rg_fixed_point_condition}
\end{equation}
The Jacobian reduces to a constant matrix,
\begin{equation}
	J_{ij}(X_*)=
	\frac{1}{B'(X_*)}
	\left.
	\frac{\partial F_i(X)}{\partial X_j}
	\right|_{X=X_*}.
	\label{eq:rg_jacobian}
\end{equation}
For a diagonalizable Jacobian, the general linearized deformation around the fixed point takes the form
\begin{equation}
	\delta X(s)=\sum_n C_n\mathbf{e}_n e^{\nu_n s},
	\qquad
	J(X_*)\mathbf{e}_n=\nu_n\mathbf{e}_n,
	\label{eq:rg_linearized_modes}
\end{equation}
where $\nu_n$, $\mathbf{e}_n$, and $C_n$ denote the eigenvalues, eigenvectors, and corresponding mode amplitudes, respectively.
Since $s\to-\infty$ corresponds to the IR limit, modes with $\operatorname{Re}\nu_n>0$ are IR irrelevant, whereas those with $\operatorname{Re}\nu_n<0$ are IR relevant.%
\footnote{Modes with vanishing real parts require further analysis beyond the linear order.}
For a fixed point with no marginal directions, the independent irrelevant deformations determine the number of free parameters in the regular IR expansion. For a single real irrelevant mode, its magnitude can be absorbed into a translation of $s$, which changes the overall energy scale. There is then no continuous dimensionless shooting parameter. In the presence of two independent real irrelevant modes, one relative amplitude remains after fixing the overall scale, allowing for a continuous family of RG trajectories. Whether these trajectories give asymptotically AdS solutions is determined by their subsequent evolution toward the UV.}

Below, we identify a UV AdS$_5$ solution and three classes of IR scaling solutions: the topological AdS$_5$ solution, the trivial AdS$_5$ solution, and the anisotropic Lifshitz solution.
The UV AdS$_5$, trivial AdS$_5$ and Lifshitz solutions correspond to finite fixed points of the RG flow, whereas the topological AdS$_5$ solution is represented by an invariant trajectory in the phase space.

\paragraph{UV AdS fixed point.}

All the solutions of interest approach the same UV AdS geometry, represented by the origin of the phase space,
\begin{equation}
	X_{\mathrm{UV}}=(0,0,0,0).
	\label{eq:uv_fixed_point}
\end{equation}
The metric constraints give $B'=C'=1$, and the eigenvalues of the Jacobian are
\begin{equation}
	\nu_{a,\pm}=-2\pm1,\qquad
	\nu_{p,\pm}=-2\pm\sqrt{4+m^2} {.}
	\label{eq:rg_uv_spectrum}
\end{equation}
For $m^2=-3$, all four eigenvalues are negative, so the UV AdS fixed point is attractive as $s\to+\infty$. 
With the standard UV normalization of the metric,%
\footnote{The standard UV normalization amounts to $u(r)/r^2\to1$ and $h(r)/r^2\to1$, which ensure a Minkowski boundary metric and implies $e^s/r\to1$ and $C-s\to0$.}
the leading asymptotic behavior of the phase-space variables is
\begin{equation}
	X(s)= e^{-s}(b,0,M,-M)+o(e^{-s}).
\end{equation}
The UV source ratio can thus be read off directly from the RG trajectory as
\begin{equation}
	g=\frac{M}{b}
	=\lim_{s\to+\infty}\frac{p(s)}{a(s)}.
	\label{eq:rg_uv_source_ratio}
\end{equation}
In the $(a,p)$ plane, $g$ is the slope of the tangent to the trajectory at the origin.
Different IR configurations can therefore give rise to the same UV sources if the corresponding trajectories approach the origin along the same direction in this plane.

\paragraph{Topological AdS trajectory.}

The topological AdS geometry is represented by an invariant trajectory rather than a finite fixed point in the phase space introduced in Eq.~\eqref{eq:rg_variables}. Setting $v_a=p=v_p=0$, we have $B'=C'=1$ and $da/ds=-a$, which gives
\begin{equation}
	X_{\mathrm{top}}(s)
	=(a_0e^{-s},0,0,0),
	\qquad a_0>0.
	\label{eq:rg_topological_orbit}
\end{equation}
This is an AdS$_5$ geometry with a constant axial gauge field $A_z\neq0$ and a vanishing scalar field.
This configuration corresponds to the IR scaling solution of the topological semimetal.

 {To construct the topological solution family, we turn on regular deformations around this trajectory in the IR. The linearized equations and their solutions are given in Appendix~\ref{app:topological_ads}. There is a single regular transverse deformation in the scalar sector, which decays exponentially in the inverse radial energy scale, reflecting the suppression of the scalar field by the axial field in the IR. 
The regular topological IR expansion thus contains one dimensionless shooting parameter, denoted by $c_{\mathrm{top}}$. This IR structure is present for all the bulk couplings considered here.}

\paragraph{Trivial AdS fixed point.}

 {When the scalar field approaches the nonzero minimum of its potential and the axial field vanishes, the IR geometry is also AdS$_5$. The corresponding finite fixed point and the metric derivatives are
\begin{equation}
\begin{aligned}
	X_{\mathrm{triv}}=(0,0,p_0,0), \qquad p_0\equiv\sqrt{-\frac{m^2}{\lambda}}.\\
    B'=C'=H_0, \qquad H_0\equiv\sqrt{1+\frac{(m^2)^2}{24\lambda}}.
	\label{eq:trivial_fixed_point}    
\end{aligned}
\end{equation}
The AdS radius $L_{\mathrm{IR}}=H_0^{-1}$ is smaller than that of the UV geometry. 
The trivial AdS fixed point exists for all $m^2<0$ and $\lambda>0$. 

However, the possibility of realizing it as the IR limit of solutions with nonzero $b$ depends on the bulk couplings.
The scalar and axial perturbations decouple at linear order around this fixed point, as shown in Appendix~\ref{app:trivial_ads}. 
The scalar sector always contains one IR-irrelevant mode, whereas an IR-irrelevant axial mode exists only if $2q^2p_0^2>3H_0^2$.
For $m^2=-3$, this condition translates into the following constraint on the bulk couplings:
\begin{equation}
	\lambda<2q^2-\frac{3}{8}.
	\label{eq:rg_trivial_axial_condition}
\end{equation}
In this regime the independent axial and scalar deformations give rise to a dimensionless shooting parameter $c_{\mathrm{triv}}$, defined in Appendix~\ref{app:trivial_ads}. 
The axial field can grow as we move away from the IR, and the trivial fixed point can serve as the IR limit of a continuous family of the trivial semimetal solutions with nonzero $b$.
}

\paragraph{Lifshitz fixed point.}

There are also finite fixed points at which both the axial and scalar fields are nonzero.
Introducing the anisotropy exponent $\beta=C'_*/B'_*$, the fixed-point conditions~\eqref{eq:rg_fixed_point_condition} and the metric constraints~\eqref{eq:rg_metric_constraint} and \eqref{eq:rg_hamiltonian} give
\begin{equation}
	\begin{aligned}
		a_*^2=\frac{2(1-\beta)}{\beta},\quad v_{a*}=\beta B'_*a_*,\quad p_*^2=-\frac{m^2+q^2a_*^2}{\lambda},\quad v_{p*}=0,\quad (B'_*)^2=\frac{2q^2p_*^2}{3\beta}.
	\end{aligned}
	\label{eq:rg_lifshitz_parameters}
\end{equation}
Here and below, the subscript $*$ denotes quantities evaluated at a Lifshitz fixed point.
Since $B'_*$ and $C'_*$ are constant, the metric takes the anisotropic scaling form
\footnote{Constant coordinate rescalings have been used to absorb the integration constants in $B$ and $C$.}
\begin{equation}
	\begin{aligned}
		ds^2&=d\rho^2+
		e^{2B'_*\rho}(-dt^2+dx^2+dy^2)
		+e^{2\beta B'_*\rho}dz^2,\\
		A_z&=a_*e^{\beta B'_*\rho},
		\qquad
		\phi=p_*.
	\end{aligned}
	\label{eq:Lifshitz_IR_metric}
\end{equation}
This background is invariant under the anisotropic scaling transformation $(t,x,y)\to\Lambda(t,x,y)$, $z\to\Lambda^\beta z$, and $\rho\to\rho-\ln\Lambda/B'_*$.

Substituting Eq.~\eqref{eq:rg_lifshitz_parameters} into the Hamiltonian constraint~\eqref{eq:rg_hamiltonian} and introducing two dimensionless parameters $\mu=-\frac{m^2}{q^2}$ and $l=\frac{\lambda}{q^4}$, we obtain a cubic equation for the anisotropy exponent,
\begin{equation}
		(\mu+2)\beta^3+\left(2\mu+5-\frac34\mu^2-18\ell\right)\beta^2+(9\mu+8)\beta-15=0.
	\label{eq:rg_beta_cubic}
\end{equation}
For $m^2<0$, $q>0$, and $\lambda>0$, the conditions $a_*^2>0$ and $p_*^2>0$ in Eq.~(\ref{eq:rg_lifshitz_parameters}) restrict the physical range of $\beta$ to
\begin{equation}
	\frac{2}{\mu+2}<\beta<1,
	\label{eq:rg_beta_range}
\end{equation}
which also ensures $(B'_*)^2>0$ and satisfies the null energy condition discussed in~\cite{Copetti2017}.
 {To determine the number of physical roots of Eq.~\eqref{eq:rg_beta_cubic}, we write $\ell=\ell(\beta;\mu)$, with
\begin{equation}
	\ell(\beta;\mu)=\frac{1}{24}\left(\mu+2-\frac{2}{\beta}\right)\left(\frac{10}{\beta}+\frac{14}{3}+\frac{4\beta}{3}-\mu\right).
	\label{eq:rg_lifshitz_root_function}
\end{equation}
At the lower end of the interval~\eqref{eq:rg_beta_range}, $\ell$ vanishes, while at the upper end, $\ell(1;\mu)=\ell_1$. 
For $0<\mu\leq3$, $\ell$ is monotonically increasing in the physical interval. 
For $\mu>3$, it has a maximum at $\beta=\frac12(3-\sqrt{(9\mu-22)/(\mu+2)})$. 
The two boundaries governing the existence of the Lifshitz fixed points are thus
\begin{equation}
	\begin{aligned}
		\ell_1&=\frac{1}{24}\mu(16-\mu),\\
		\ell_2&=\frac{1}{720}\bigg[
		428+248\mu-3\mu^2+(9\mu-22)\sqrt{(\mu+2)(9\mu-22)}
		\bigg],
	\end{aligned}
	\label{eq:rg_lifshitz_boundaries}
\end{equation}
where $\ell_2$ is the value of $\ell$ at its maximum and is relevant for $\mu>3$.
Note that the condition at $\beta=1$ gives precisely the boundary at which the axial perturbation of the trivial AdS fixed point becomes marginal.}

 {Away from the boundaries~\eqref{eq:rg_lifshitz_boundaries}, the physical roots of Eq.~\eqref{eq:rg_beta_cubic} fall into three cases.}
\begin{itemize}
	\item No Lifshitz fixed point:
	 {$0<\mu\leq3$ and $\ell>\ell_1$,}
	or $\mu>3$ and $\ell>\ell_2$.

	\item One Lifshitz fixed point:
	$\mu>0$ and $0<\ell<\ell_1$.

	\item Two distinct Lifshitz fixed points:
	$\mu>3$ and $\max(0,\ell_1)<\ell<\ell_2$.
\end{itemize}
 {At $\ell=\ell_1>0$, a Lifshitz branch reaches the endpoint $\beta=1$ of the physical interval, whereas at $\ell=\ell_2$ for $\mu>3$, two roots coincide inside the interval.}

 {In this work, we focus on the parameter region $\mu>0$ and $0<\ell<\ell_1$, where the Lifshitz fixed point is unique.
For $m^2=-3$, the condition $\ell<\ell_1$ is equivalent to $\lambda<2q^2-3/8$, precisely the condition for the existence of an IR-irrelevant axial deformation of the trivial AdS fixed point Eq.~\eqref{eq:app_ell1}.
In this region, the regular IR deformations about the topological and trivial AdS fixed points each contain one dimensionless shooting parameter, and both the topological and trivial families of regular domain-wall solutions exist.
Even within this region, the structure of the near-critical RG flows can change qualitatively with the couplings, as we will show by examining the complete Lifshitz RG spectrum in the next subsection.}

\subsection{Coupling dependence of the Lifshitz RG spectrum}

\noindent  {The topological and trivial solutions approach different AdS fixed points in the IR, yet their RG flows can pass close to the same Lifshitz fixed point.
To understand how these flows approach and depart from the Lifshitz scaling regime, it is important to distinguish the deformations of the Lifshitz critical solution itself from those governing the neighboring flows. 
The critical solution connecting the Lifshitz geometry in the IR to the UV AdS geometry is constructed by turning on an IR-irrelevant deformation, as in \cite{Landsteiner2016,Copetti2017}. 
In the neighboring topological and trivial solutions, the Lifshitz scaling regime occurs at intermediate energy scales. 
As we flow toward the IR, the relevant perturbations around the Lifshitz geometry grow and eventually drive the solutions away from this regime. 
The full spectrum of the Lifshitz fixed point therefore contains information about the structure of the near-critical solution families, in addition to determining the allowed IR deformations of the Lifshitz solution. 
We now investigate how this spectrum changes with the bulk couplings.}

 {Using the fixed-point relations~\eqref{eq:rg_lifshitz_parameters}, the Jacobian in Eq.~\eqref{eq:rg_jacobian} evaluated at a Lifshitz fixed point takes the form}
\begin{equation}
	J=\frac{1}{B'_*}
	\begin{pmatrix}
		(1-2\beta)B'_* &
		\dfrac{\beta+2}{3\beta} &0&0\\
		3\beta B_*'^2 &
		(\beta-4)B'_*&4q^2a_*p_*&0\\
		0&0&0&1\\
		2q^2a_*p_*&0&2\lambda p_*^2&
		-(3+\beta)B'_*
	\end{pmatrix}.
	\label{eq:rg_lifshitz_jacobian}
\end{equation}
 {The axial and scalar deformations are coupled at linear order around this geometry, since both fields are nonzero at the fixed point.
The characteristic polynomial of $J$ is quadratic in $\nu(\nu+3+\beta)$ and can be written as}
\begin{equation}
	\begin{aligned}
		\det(\nu I-J)
		={}&\left[
		\nu(\nu+3+\beta)-2(1-\beta)(3-\beta)
		\right]\\
		&\times\left[
		\nu(\nu+3+\beta)-2K_p
		\right]
		-4(\beta+2)K_a,
	\end{aligned}
	\label{eq:rg_characteristic}
\end{equation}
where
\begin{equation}
	K_p=\frac{\lambda p_*^2}{B_*'^2},
	\qquad
	K_a=\frac{q^2a_*^2}{B_*'^2}.
\end{equation}
The four eigenvalues are therefore given by
\begin{equation}
	\nu_{1,2}
	=-\frac{3+\beta}{2}\pm\sqrt{D_+},
	\qquad
	\nu_{3,4}
	=-\frac{3+\beta}{2}\pm\sqrt{D_-},
	\label{eq:rg_eigenvalues}
\end{equation}
with
\begin{equation}
	\begin{aligned}
		D_\pm={}
		\frac{(3+\beta)^2}{4}
		+(1-\beta)(3-\beta)+K_p\pm\sqrt{
			\left[(1-\beta)(3-\beta)-K_p\right]^2
			+4(\beta+2)K_a}.
	\end{aligned}
	\label{eq:rg_discriminants}
\end{equation}
Within the physical range of $\beta$, one always has $D_+>(3+\beta)^2/4$, implying $\nu_1>0$ and $\nu_2<0$.
The remaining two eigenvalues are real for $D_->0$ and form a complex-conjugate pair for $D_-<0$.
The condition $D_-=0$ thus defines the boundary between the real and complex RG spectra.

\begin{figure}[t]
	\centering
	\includegraphics[width=10cm]
	{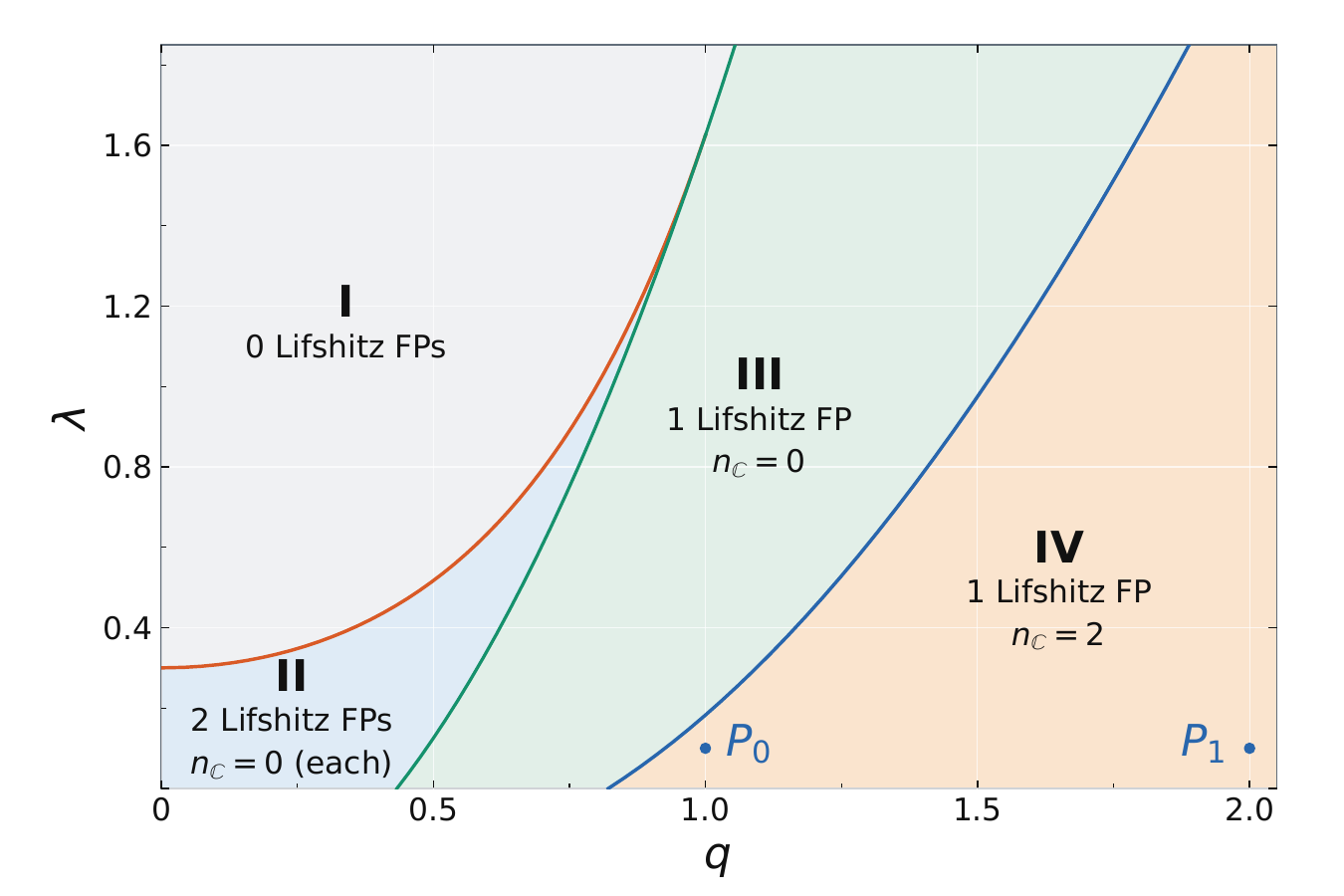}
	\caption{
		Classification of the Lifshitz fixed points in the $(q,\lambda)$ parameter space for $m^2=-3$, according to their number and linearized RG spectra.
        Here, $n_{\mathbb C}$ denotes the number of nonreal eigenvalues of the Jacobian at each Lifshitz fixed point.
        The points $P_0$ and $P_1$ denote $(q,\lambda)=(1,0.1)$ and $(2,0.1)$, respectively.
         {The boundary $D_-=0$ between regions III and IV marks the onset of oscillatory RG flows near the Lifshitz fixed point.}
	}
	\label{fig:parameter_space}
\end{figure}

For $m^2=-3$, which we adopt throughout the remainder of this work, combining the existence conditions derived in the previous subsection with the linearized spectra of the Lifshitz fixed points, we classify the $(q,\lambda)$ parameter space into four regions, as illustrated in Fig.~\ref{fig:parameter_space}:
\begin{itemize}
    \item Region I: no physical Lifshitz fixed point.
    \item Region II: two distinct Lifshitz fixed points, both with entirely real spectra.
    \item Region III: a single Lifshitz fixed point with four real eigenvalues.
    \item Region IV: a single Lifshitz fixed point with two real eigenvalues and a pair of complex-conjugate eigenvalues.
\end{itemize}
The two Lifshitz fixed points in region II differ in the number of IR-irrelevant directions.
The fixed point with the smaller value of $\beta$ admits one irrelevant and three relevant deformations, whereas the other admits two irrelevant and two relevant deformations.
The latter allows for a continuous family of asymptotically AdS solutions with Lifshitz IR asymptotics, parametrized by a single dimensionless shooting parameter, whose existence we have verified numerically for representative values of the bulk couplings.
Along the boundary $\ell=\ell_1>0$, a Lifshitz fixed point merges with the trivial AdS fixed point, at which one of the axial eigenvalues vanishes.
Along the boundary $\ell=\ell_2$ for $\mu>3$, the two Lifshitz fixed points coalesce into a single degenerate fixed point with a zero eigenvalue.
In both cases, the RG flow along the marginal direction is governed by nonlinear terms beyond the linearized analysis.
The phase structure of regions I and II and the marginal RG flows along the boundaries will be investigated in future work.

 {Regions III and IV each contain a single Lifshitz fixed point, but the RG flows in its vicinity differ qualitatively.
While all four eigenvalues are real in region III, the Lifshitz spectrum in region IV consists of two real eigenvalues of opposite signs and a complex-conjugate pair with negative real parts,
\begin{equation}
    \nu_1>0,\qquad \nu_2<0,\qquad
    \nu_{3,4}=-\eta\pm i\sigma,
    \label{eq:rg_focus_spectrum}
\end{equation}
where
\begin{equation}
    \eta=\frac{3+\beta}{2}>0,
    \qquad
    \sigma=\sqrt{-D_-}>0.
\end{equation}
The fixed point thus has one IR-irrelevant direction and three IR-relevant directions, with the complex-conjugate pair giving rise to spiraling RG flows in its vicinity.
In the remainder of this work, we focus primarily on region IV, which includes the original parameter choice $P_0=(1,0.1)$ of \cite{Landsteiner2016}.
We mainly use $P_1=(2,0.1)$ as a representative example to illustrate the consequences of this spiral structure and also examine region III for comparison.%
\footnote{The imaginary part $\sigma$ of the complex RG eigenvalues is larger at $P_1$ than at $P_0$, making the successive folds in the UV source map easier to resolve numerically.}
}

The single irrelevant direction determines the regular IR deformation of the Lifshitz fixed point,
\begin{equation}
	X(s)=X_*+C_L\mathbf e_1 e^{\nu_1s}
	+\cdots,
	\label{eq:rg_lifshitz_irrelevant_mode}
\end{equation}
where $\mathbf e_1$ is the eigenvector associated with $\nu_1$ and $C_L$ is the corresponding mode amplitude.
Since the magnitude of $C_L$ can be absorbed into a translation of $s$, the single irrelevant direction gives rise to two distinct RG trajectories, corresponding to the two signs of $C_L$.
For the parameters considered here, only one of these trajectories reaches the UV AdS fixed point.
The regular trajectory connecting the Lifshitz fixed point to the UV AdS fixed point is therefore unique, in contrast to the topological and trivial solution families, each parametrized by a continuous dimensionless shooting parameter.
This unique trajectory defines the Lifshitz critical solution and determines the critical source ratio $g_c=(M/b)_c$.

Among the three IR-relevant modes, the complex-conjugate pair has a larger real part than the real mode, i.e.,
\begin{equation}
    \operatorname{Re}\nu_{3,4}=-\eta>\nu_2
\end{equation}
Consequently, as $s$ increases, the complex modes decay more slowly than the real relevant mode and dominate the asymptotic evolution within the relevant subspace.

\section{Discrete scale invariance in the near-critical solution space}
\label{sec:DSI}

\noindent  {In both regions III and IV of Fig.~\ref{fig:parameter_space}, there are topological and trivial solution families with AdS geometries in the IR. As the solutions in either family approach the Lifshitz critical solution, their RG flows exhibit approximate Lifshitz scaling over an increasingly large range of energy scales. While this is a common feature of the two regions, the way in which the solutions approach the Lifshitz limit is qualitatively different. In region IV, the relevant perturbations oscillate as functions of the logarithmic RG scale. How is this property of the RG flows reflected in the boundary theory?

To address this question, we first investigate the relation between the RG evolution near the Lifshitz fixed point and the distribution of the neighboring bulk solutions. We then examine how this distribution is mapped to the UV sources and responses. As we will see, the oscillatory RG evolution gives rise to multiple solutions at identical boundary sources, and these solutions form a hierarchy whose scaling properties are determined by the Lifshitz RG spectrum.}

\subsection{RG evolution of the near-critical solution families}

\noindent  {At fixed bulk couplings, the regular IR deformations of the topological and trivial AdS fixed points each contain one dimensionless shooting parameter, $c_{\mathrm{top}}$ or $c_{\mathrm{triv}}$, as discussed in section~\ref{sec:RG}.
For the couplings studied here, the two families approach the same Lifshitz critical solution as their respective shooting parameters tend to limiting values $c_i^*$.
We measure the distance from each limiting value by}
\begin{equation}
    h=\left|\frac{c_i-c_i^*}{c_i^*}\right|,
    \qquad i\in\{\mathrm{top},\mathrm{triv}\} {.}
\end{equation}
 {The parameter $h$ labels different solutions within a family.
As we will see, integrating solutions with different values of $h$ to the UV boundary can yield the same source ratio $g=M/b$.}

 {Following a near-critical solution from the UV toward the IR, we first encounter a regime of approximate Lifshitz scaling.
Below a crossover scale $\Lambda_*$, the flow departs from this regime and approaches the IR AdS fixed points of the corresponding family.
As $h$ decreases, the crossover moves to lower energy scales.
In the limiting critical solution, Lifshitz scaling extends all the way to the IR.}

 {To determine how $\Lambda_*$ depends on $h$, we follow the direction of the numerical integration, from the IR toward the UV.
In region IV, the Lifshitz spectrum consists of one irrelevant eigenvalue $\nu_1>0$, one real relevant eigenvalue $\nu_2<0$, and a complex-conjugate pair $-\eta\pm i\sigma$, as in Eq.~\eqref{eq:rg_focus_spectrum}.}
Let $\mathbf e_j$ denote the eigenvectors, with $\mathbf e_4=\bar{\mathbf e}_3$. 
Near the fixed point $X_*$, we decompose the deviation from the Lifshitz fixed point as
\begin{equation}
    \delta X=X-X_*=\chi_1\mathbf e_1+\chi_2\mathbf e_2
    +Z\mathbf e_3+\bar Z\mathbf e_4,
    \label{eq:rg_mode_decomposition}
\end{equation}
where $\chi_1$ and $\chi_2$ are real and $Z=Z_R+iZ_I$ parametrizes the two real degrees of freedom associated with the complex pair.
In the linearized approximation, the eigenmode amplitudes evolve as
\begin{equation}
    \begin{aligned}
        \chi_1(s;h)&=\chi_1(s_0;h)e^{\nu_1(s-s_0)},\\
        \chi_2(s;h)&=\chi_2(s_0;h)e^{\nu_2(s-s_0)},\\
        Z(s;h)&=Z(s_0;h)e^{(-\eta+i\sigma)(s-s_0)},
    \end{aligned}
    \label{eq:rg_modal_flow}
\end{equation}
 {where $s_0$ is a reference scale within the Lifshitz regime.
As $s$ increases, the three IR-relevant modes decay, while $\chi_1$ grows and eventually drives the trajectory toward the UV AdS fixed point.
Since $\nu_2<-\eta$, the complex pair gives the leading decaying perturbation for a generic trajectory.}

 {Let $s_0(h)$ denote the logarithmic RG scale at which the outward flow enters a small neighborhood of the Lifshitz fixed point.
The three IR-relevant modes decay along the outward flow and span the tangent space to the stable manifold at the fixed point.
The closer the incoming trajectory lies to the stable manifold, the longer it remains in the Lifshitz regime.
We assume that each shooting family approaches the stable manifold transversely as $h\to0$.
In the linearized approximation, the initial amplitude of the growing mode is therefore proportional to $h$ to leading order,
\begin{equation}
    |\chi_1(s_0(h);h)|=A_i h+o(h),
    \label{eq:rg_transverse_displacement}
\end{equation}
where $A_i>0$ is a family-dependent constant.}

 {We fix the axial source $b$ and compare the solutions on a common outgoing section at $s=s_{\mathrm{out}}$, still within the Lifshitz regime.
As $h\to0$, the amplitude $\chi_1(s_{\mathrm{out}};h)$ approaches the finite nonzero value of the critical solution on this section.
The exponential growth of $\chi_1$ in Eq.~\eqref{eq:rg_modal_flow} then determines the logarithmic RG interval $L(h)$ spent near the Lifshitz fixed point.
Using Eq.~\eqref{eq:rg_transverse_displacement}, we obtain
\begin{equation}
    \begin{aligned}
        L(h)&\equiv s_{\mathrm{out}}-s_0(h)\\
        &=\frac{1}{\nu_1}\ln\frac{|\chi_1(s_{\mathrm{out}};h)|}
        {|\chi_1(s_0(h);h)|}\\
        &=-\frac{1}{\nu_1}\ln h+L_i+o(1),
    \end{aligned}
    \label{eq:rg_residence_time}
\end{equation}
where $L_i$ is a finite matching constant that depends on the solution family and the choice of the incoming and outgoing sections.}

 {The logarithmic growth of $L(h)$ has a direct interpretation in the boundary theory.
Since $e^s$ sets the energy scale, we identify $\Lambda_*\propto e^{s_0(h)}$.
At fixed $e^{s_{\mathrm{out}}}/b$, Eq.~\eqref{eq:rg_residence_time} gives
\begin{equation}
    \frac{\Lambda_*}{b}\propto e^{-L(h)}\propto h^{1/\nu_1}.
\end{equation}
The scale $\Lambda_*$ marks the crossover from intermediate Lifshitz scaling to the low-energy behavior of the corresponding AdS geometry.}

 {During the same interval, the magnitude of the complex perturbation is multiplied by $e^{-\eta L(h)}$ and its phase advances by $\sigma L(h)$.
Assume that the incoming amplitude $Z(s_0(h);h)$ tends to a finite nonzero value as $h\to0$.
On the outgoing section, we measure the deviation from the critical trajectory by $\Delta Z(s_{\mathrm{out}};h)=Z(s_{\mathrm{out}};h)-Z_{\mathrm{crit}}(s_{\mathrm{out}})$.
At linear order $Z_{\mathrm{crit}}=0$, since the critical solution leaves the fixed point along $\mathbf e_1$.
Combining Eqs.~\eqref{eq:rg_modal_flow} and~\eqref{eq:rg_residence_time} in this approximation, we obtain
\begin{equation}
    \Delta Z(s_{\mathrm{out}};h)
    \sim \widetilde Z_i\,h^\kappa e^{-i\omega_{\log}\ln h},
    \label{eq:rg_shooting_scaling}
\end{equation}
where $\widetilde Z_i$ is a complex matching coefficient for family $i$ on the chosen section.}
The decay exponent and logarithmic frequency,
\begin{equation}
    \kappa=\frac{\eta}{\nu_1},
    \qquad
    \omega_{\log}=\frac{\sigma}{\nu_1},
\end{equation}
are determined solely by the Lifshitz RG spectrum.
 {Beyond linear order, the subtraction of the critical trajectory is important.
Matching to a finite outgoing section can also mix the two real components of the perturbation.
A nonsingular linear transformation of these components distorts the spiral but preserves the leading power of $h$ and the period in $\ln h$.}

\begin{figure}[tbp]
    \centering
    \subfigure[]{
        \includegraphics[width=0.48\columnwidth]{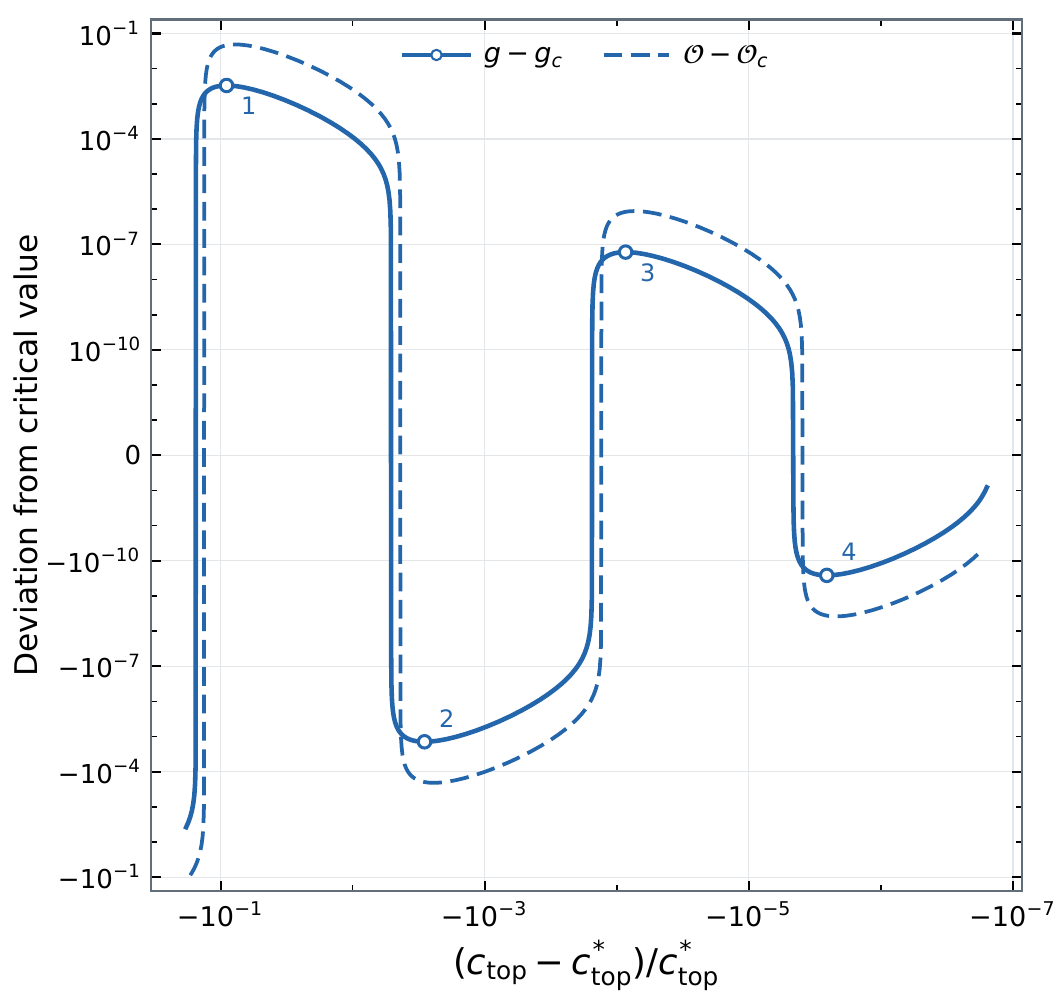}}
    \hfill
    \subfigure[]{
        \includegraphics[width=0.48\columnwidth]{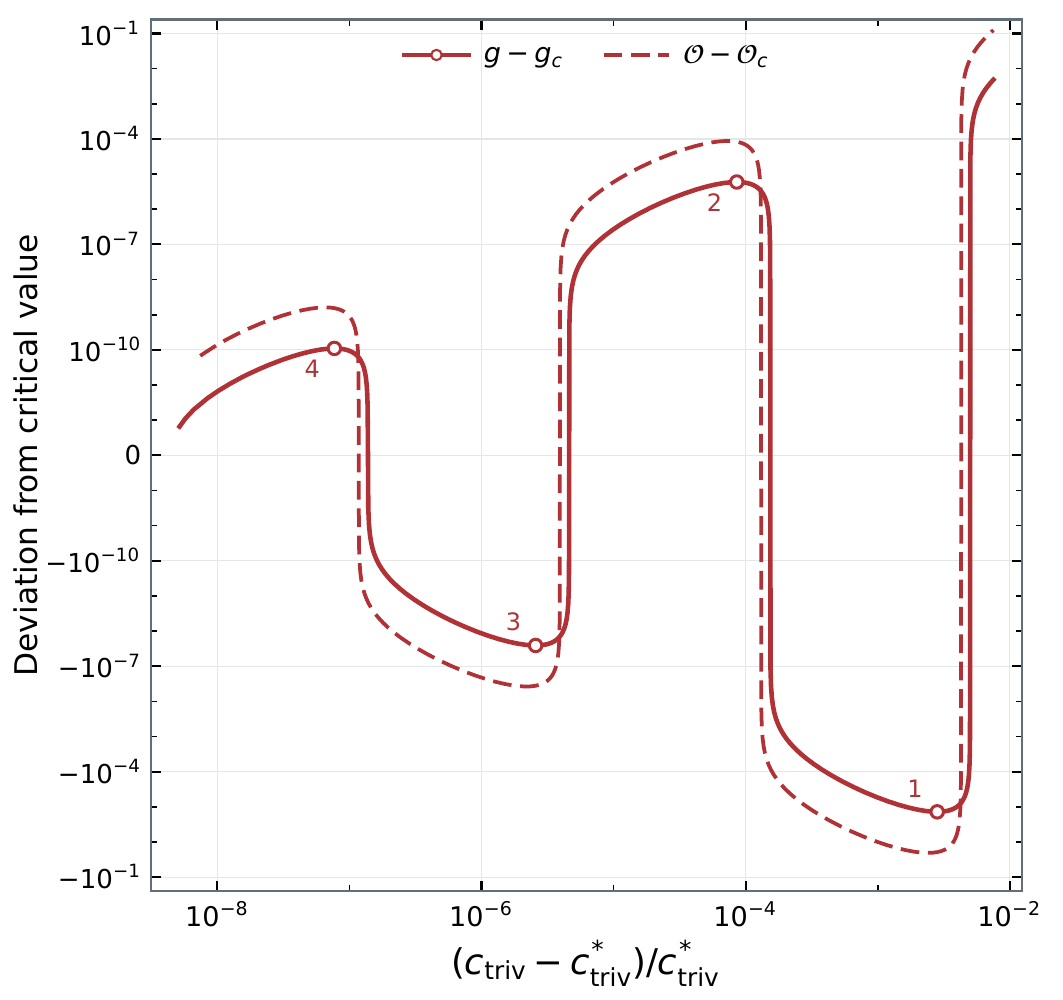}}

    \par\medskip

    \subfigure[]{
        \includegraphics[width=0.48\columnwidth]{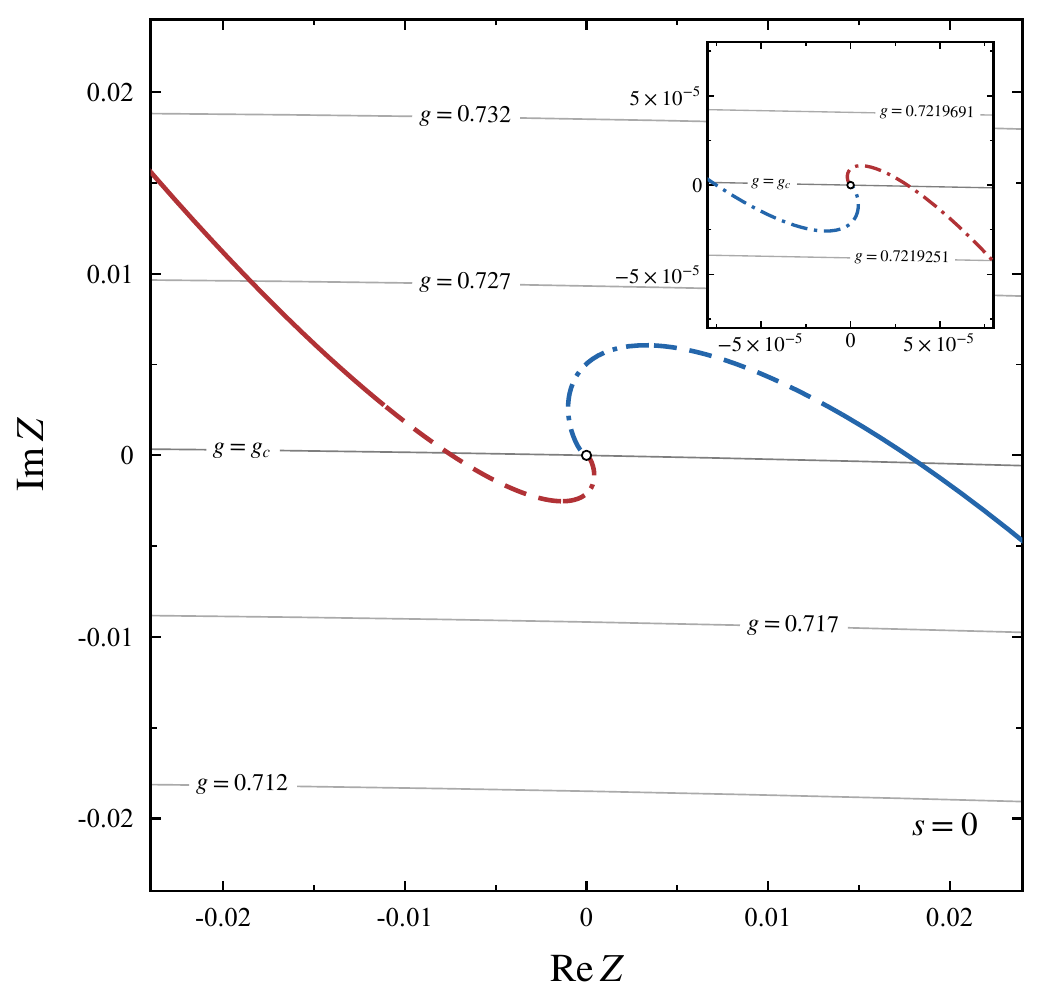}}
    \hfill
    \subfigure[]{
        \includegraphics[width=0.48\columnwidth]{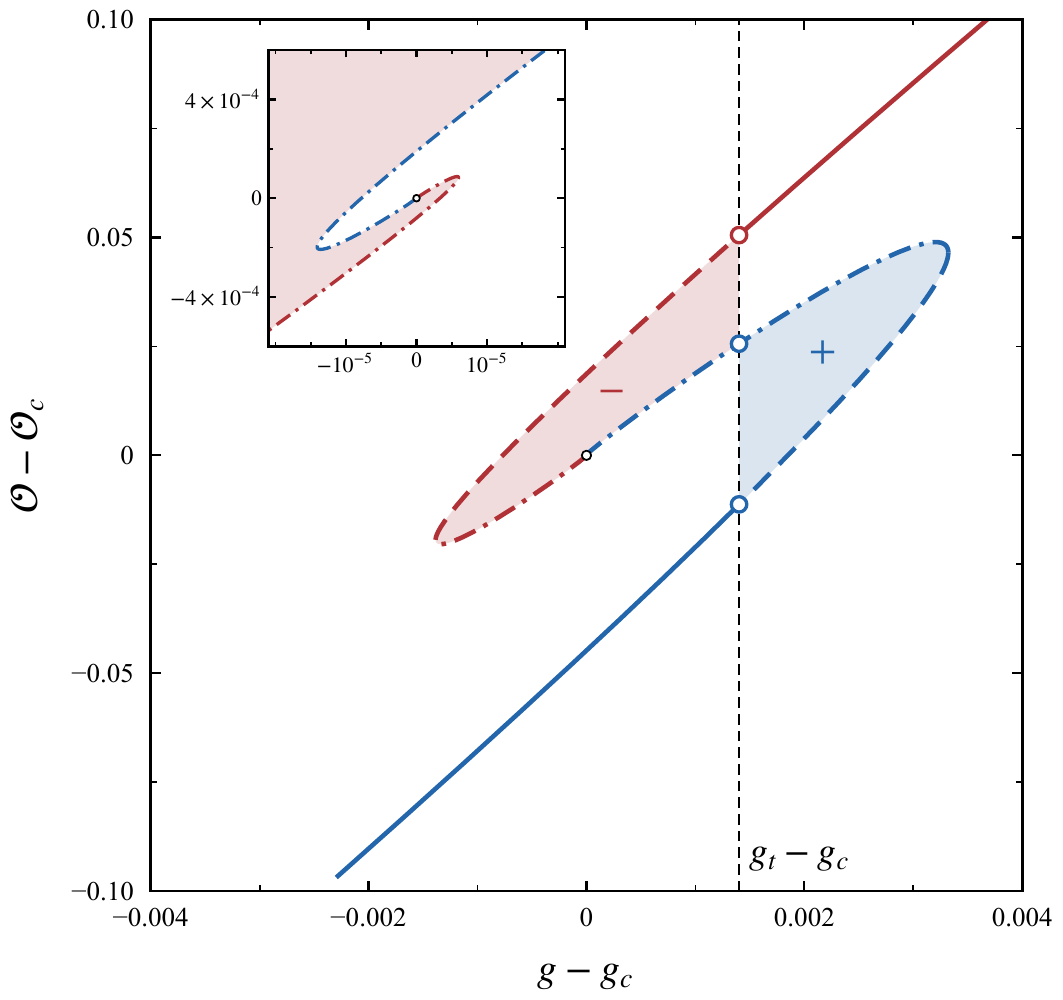}}
    \caption{Near-critical solution families at $P_1$ ($q=2$, $\lambda=0.1$), with blue and red denoting the topological and trivial solution families, respectively.
    (a)(b) Successive folds of the topological and trivial solution families, respectively.
    The deviations of the UV source $g$ (solid curves) and the normalized scalar response $\mathcal O$ (dashed curves) from their critical values are plotted against the signed relative deviation of the corresponding IR shooting parameter.
    Numbered circles mark successive extrema of $g$ in order of decreasing $h$.
    The vertical axes use a sign-preserving logarithmic scale.
    (c) Spiral structure of the solution families in the complex-mode plane on the fixed radial section $s=0$, with gray lines indicating contours of constant $g$.
    (d) Spiral structure in the source-response plane.
    In (c) and (d), solid, dashed, and dash-dotted curves represent the lowest-energy solutions found at fixed sources, the subdominant outer branches and the inner branches, respectively, while black open circles mark the Lifshitz critical solution.
    In (d), the three colored open circles on the vertical dashed line represent solutions at the same source $g=g_t$.
    The blue and red shaded regions, labeled $+$ and $-$, represent the energy differences $\mathcal{E}_{\mathrm{inner}}-\mathcal{E}_{\mathrm{top}}$ and $\mathcal{E}_{\mathrm{triv}}-\mathcal{E}_{\mathrm{inner}}$, respectively.
    The cancellation of these two signed areas determines the first-order transition point $g_t$.
    The insets in (c) and (d) magnify the vicinity of the Lifshitz critical solution.
    }
    \label{fig:multifold}
\end{figure}

 {There are thus two related but distinct manifestations of the complex RG eigenvalues. At fixed $h$, a single solution rotates in the relevant mode plane as the radial scale changes. At fixed $s_{\mathrm{out}}$, different solutions rotate relative to the critical solution as $h$ decreases. Each point on this second spiral represents a different bulk solution. The latter structure is seen numerically in Fig.~\ref{fig:multifold}(c), where the topological and trivial solution families are projected onto the complex-mode plane at $s=0$ in the numerical normalization. Both families wind around the same limiting point with decreasing amplitude. The complex RG spectrum therefore controls the organization of an entire family of solutions, even though the individual solutions eventually reach AdS geometries rather than the Lifshitz geometry in the IR. In the next subsection, we study the imprint of this structure on the boundary theory.}

\subsection{Multiple solutions at identical UV sources}

\noindent The spiral structure found above characterizes the bulk solutions on a common radial section. To understand its physical consequences, we now follow these solutions to the UV AdS boundary. We work at fixed $b$ and consider the dimensionless source $g=M/b$ and the normalized scalar response $\mathcal O=O/b^3$. The renormalization prescription for $O$ is given in Appendix~\ref{app:renormalization}.

At leading order in the near-critical limit $h\to0$, the UV quantities $g$ and $\mathcal O$ depend only on the two components of the complex mode $Z$ on the outgoing section.
In the linearized Lifshitz regime, the growing mode $\chi_1$ is tangent to the critical trajectory, along which both UV quantities remain unchanged.
The contribution from $\chi_2$ is subleading since $\nu_2<-\eta$, so that this mode decays faster than the complex modes along the outward flow.
We can therefore expand $g$ and $\mathcal O$ to linear order in $(\Delta Z_R,\Delta Z_I)$ around the critical solution,
\begin{equation}
    \begin{pmatrix}
        g-g_c\\
        \mathcal O-\mathcal O_c
    \end{pmatrix}
    =
    \begin{pmatrix}
        T_{11} & T_{12}\\
        T_{21} & T_{22}
    \end{pmatrix}
    \begin{pmatrix}
        \Delta Z_R\\
        \Delta Z_I
    \end{pmatrix},
    \label{eq:rg_uv_matching}
\end{equation}
where $g_c$ and $\mathcal O_c$ are the critical values, and $T$ is the Jacobian of the UV map with respect to $(\Delta Z_R,\Delta Z_I)$ evaluated at the critical solution.
This linear mapping is illustrated by the approximately parallel constant-$g$ contours in Fig.~\ref{fig:multifold}(c).
Successive folds in the source map occur whenever the spiral becomes tangent to these contours.

Combining Eqs.~(\ref{eq:rg_shooting_scaling}) and (\ref{eq:rg_uv_matching}), we obtain the leading log-periodic dependence of the UV source and scalar response on the shooting parameter,
\begin{equation}
    \begin{aligned}
        g(h)-g_c
        &\simeq\mathcal A_g h^\kappa
        \cos(\omega_{\log}\ln h+\delta_g),\\
        \mathcal O(h)-\mathcal O_c
        &\simeq\mathcal A_{\mathcal O}h^\kappa
        \cos(\omega_{\log}\ln h+\delta_{\mathcal O}),
    \end{aligned}
    \label{eq:rg_logperiodic_source}
\end{equation}
where the amplitudes and phase shifts depend on the UV matching and the solution family.

An important consequence is that approaching the critical solution in the bulk does not correspond to a monotonic variation of the UV source. The numerical results at $P_1$, i.e., $(q,\lambda)=(2,0.1)$, are shown in Fig.~\ref{fig:multifold}(a) and (b). 
Both the topological and trivial solution families exhibit oscillations of $g$ and $\mathcal O$ around their critical values. 
In particular, the extrema of $g(h)$ mark turning points of the source map where the spiral in the complex-mode plane is tangent to a constant-$g$ contour, as shown in Fig.~\ref{fig:multifold}(c).
Between successive turning points, the source map traces different branches over overlapping intervals of $g$. 
Consequently, several values of the IR shooting parameter can yield exactly the same UV source ratio. 

The relative phase between the source and response oscillations generally displaces their extrema and gives rise to the spiral in the $(g,\mathcal O)$ plane shown in Fig.~\ref{fig:multifold}(d).
Multiple intersections of a vertical line with the spirals represent distinct regular solutions at identical sources.
These solutions can differ in their scalar responses and, across the two families, in their IR geometries and anomalous Hall conductivities.
At $g=g_c$, each family admits an infinite sequence of solutions converging to the critical solution, whereas for $g\ne g_c$, only finitely many solutions exist.
Before determining which solution is thermodynamically preferred at fixed sources, we examine the hierarchy of scales associated with successive folds.

\subsection{Discrete scale invariance and scaling hierarchy}
\label{subsec:DSI_hierarchy}

\noindent The folded solution families have a simple scaling structure despite the nonmonotonic dependence of the boundary quantities on the shooting parameters. To see its origin, consider two near-critical solutions in the same family whose logarithmic intervals of approximate Lifshitz scaling differ by $2\pi/\sigma$. The relevant complex modes then accumulate the same phase modulo $2\pi$, whereas their magnitudes differ by a factor of $e^{-2\pi\eta/\sigma}$. From Eq.~\eqref{eq:rg_residence_time}, this additional interval corresponds to a discrete rescaling of the shooting parameter,
\begin{equation}
    h\longrightarrow e^{-2\pi\nu_1/\sigma}h,
    \qquad
    \Lambda_*\longrightarrow e^{-2\pi/\sigma}\Lambda_*.
    \label{eq:rg_dsi_period}
\end{equation}
Under this transformation the leading deviations of the boundary quantities from their critical values transform as
\begin{equation}
    \begin{pmatrix}
        g-g_c\\
        \mathcal O-\mathcal O_c
    \end{pmatrix}
    \longrightarrow e^{-2\pi\eta/\sigma}
    \begin{pmatrix}
        g-g_c\\
        \mathcal O-\mathcal O_c
    \end{pmatrix}.
    \label{eq:rg_dsi_boundary}
\end{equation}
Thus the structure of either family in the source-response plane is reproduced on successively smaller scales around the critical solution. This is the discrete scale invariance (DSI) of the near-critical solution families.

A useful quantitative test of this scaling is provided by the successive extrema of the source.
Let $h_n$ denote the position of the $n$th extremum of $g(h)$, ordered toward $h=0$.
According to Eq.~(\ref{eq:rg_logperiodic_source}), successive extrema are separated by a phase difference of $\pi$, yielding the asymptotic ratios
\begin{equation}
    \begin{aligned}
        \frac{h_{n+1}}{h_n}
        &\longrightarrow e^{-\pi\nu_1/\sigma},\\
        \left|
        \frac{g(h_{n+1})-g_c}
        {g(h_n)-g_c}
        \right|
        &\longrightarrow e^{-\pi\eta/\sigma}.
    \end{aligned}
    \label{eq:rg_fold_ratios}
\end{equation}
The successive extrema of $\mathcal O(h)$ obey the same ratios, since $\mathcal O(h)$ and $g$ share the same decay exponent $\kappa$ and logarithmic frequency $\omega_{\log}$.
The ratios are the same for the two solution families at a given Lifshitz fixed point, independent of their amplitudes and phases. 
They vary with the bulk couplings through the Lifshitz spectrum.

For $P_1$, we find $\beta \approx 0.729412$, and the Lifshitz spectrum is
\begin{equation}
        \nu_1\approx 1.200102,\qquad
        \nu_2\approx -4.929514, \qquad \nu_{3,4}\approx -1.864706\pm1.074848i,
    \label{eq:rg_P1_spectrum}
\end{equation}
with $g_c\approx 0.721947$ and $\mathcal O_c\approx 6.803606$.
The spectrum predicts the spacing and amplitude ratios in Eq.~(\ref{eq:rg_fold_ratios}) to be $0.029966$ and $0.004295$, respectively.
As shown in Table~\ref{tab:p1-multifold-extrema}, the numerical ratios for both $g$ and $\mathcal O$ in the topological and trivial families converge rapidly to the predicted values as $h$ decreases.
The source deviation $|g-g_c|$ decreases by more than two orders of magnitude between successive folds, making the inner folds increasingly difficult to resolve numerically.
\begin{table}[H]
\centering
\begingroup
\small
\setlength{\tabcolsep}{2.8pt}
\setlength{\doublerulesep}{1.2pt}
\renewcommand{\arraystretch}{1.12}
\resizebox{\linewidth}{!}{%
\begin{tabular}{@{}lcrrrcrrrc@{}}
\hline\hline
\noalign{\vskip 2pt}
 & & \multicolumn{4}{c}{Source $g$}
     & \multicolumn{4}{c}{Response $\mathcal O$} \\
\cline{3-6}\cline{7-10}
Family & $n$ & $h_n$ & $\Delta g_n$ & $h_{n+1}/h_n$ & $R_g$
             & $h_n$ & $\Delta\mathcal O_n$ & $h_{n+1}/h_n$ & $R_{\mathcal O}$ \\
\hline
Topological & 1 & $9.016\times10^{-2}$ & $3.321\times10^{-3}$ & $0.031688$ & $0.004240$ & $7.743\times10^{-2}$ & $4.893\times10^{-2}$ & $0.031420$ & $0.004238$ \\
 & 2 & $2.857\times10^{-3}$ & $-1.408\times10^{-5}$ & $0.030021$ & $0.004295$ & $2.433\times10^{-3}$ & $-2.074\times10^{-4}$ & $0.030013$ & $0.004295$ \\
 & 3 & $8.577\times10^{-5}$ & $6.047\times10^{-8}$ & $0.029968$ & $0.004295$ & $7.302\times10^{-5}$ & $8.906\times10^{-7}$ & $0.029967$ & $0.004295$ \\
 & 4 & $2.570\times10^{-6}$ & $-2.597\times10^{-10}$ & -- & -- & $2.188\times10^{-6}$ & $-3.825\times10^{-9}$ & -- & -- \\
\hline
Trivial & 1 & $2.824\times10^{-3}$ & $-1.385\times10^{-3}$ & $0.030367$ & $0.004306$ & $2.409\times10^{-3}$ & $-2.039\times10^{-2}$ & $0.030309$ & $0.004309$ \\
 & 2 & $8.575\times10^{-5}$ & $5.965\times10^{-6}$ & $0.029976$ & $0.004295$ & $7.301\times10^{-5}$ & $8.785\times10^{-5}$ & $0.029975$ & $0.004295$ \\
 & 3 & $2.571\times10^{-6}$ & $-2.562\times10^{-8}$ & $0.029966$ & $0.004295$ & $2.188\times10^{-6}$ & $-3.774\times10^{-7}$ & $0.029966$ & $0.004295$ \\
 & 4 & $7.703\times10^{-8}$ & $1.101\times10^{-10}$ & -- & -- & $6.558\times10^{-8}$ & $1.621\times10^{-9}$ & -- & -- \\
\noalign{\vskip 2pt}
\hline\hline
\end{tabular}%
}
\par\endgroup
\setlength{\abovecaptionskip}{3pt}
\caption{Extrema of $g=M/b$ and $\mathcal O = O/b^3$ at $P_1$ ($q=2$, $\lambda=0.1$).
Here $\Delta X_n=X(h_n)-X_c$ and $R_X=|\Delta X_{n+1}/\Delta X_n|$.}
\label{tab:p1-multifold-extrema}
\end{table}

\section{Zero-temperature phase structure}\label{sec:zeroT}

\noindent Having established the origin of the successive folds and their discrete scale invariance, we now investigate their consequences for the zero-temperature phase structure of the holographic Weyl semimetal.
The folds in the UV source map allow multiple regular bulk solutions to coexist at identical boundary sources.
The competition between these solutions determines the equilibrium phase structure, while their distinct IR geometries are reflected in the anomalous Hall conductivity.
In this section, we show how the self-similar RG structure manifests itself in both the renormalized energy density and the anomalous Hall conductivity, and how the competition between the folded branches leads to a first-order topological quantum phase transition.

\subsection{Energy hierarchy and first-order quantum phase transition}
\label{subsec:zeroT_energy}

\noindent Among the regular zero-temperature solutions with identical boundary sources, the ground state is determined by the lowest renormalized energy density $\mathcal E=\varepsilon/b^4$.%
\footnote{Details of the holographic renormalization are shown in Appendix ~\ref{app:renormalization}.}
The renormalized on-shell variational identity gives
\begin{equation}
    d\varepsilon=-O\,dM-J\,db,
    \label{eq:energy_variation}
\end{equation}
where $O$ and $J$ are the renormalized scalar and axial-current responses, respectively.
At fixed $b$, this reduces to
\begin{equation}
    d\mathcal E=-\mathcal O\,dg,
    \qquad
    \mathcal O= O/b^3.
    \label{eq:energy_source_response}
\end{equation}

This relation provides a direct connection between the energy density and the spiral structure in the source--response plane discussed in the preceding section.
Consider two solutions $A$ and $B$ with the same UV source $g$.
Their energy difference can be expressed as
\begin{equation}
    \mathcal E_B-\mathcal E_A
    =
    -\int_{\Gamma_{A\to B}}\mathcal O\,dg,
    \label{eq:energy_difference_integral}
\end{equation}
where $\Gamma_{A\to B}$ denotes the oriented trajectory connecting the two solutions along the corresponding solution families in the $(g,\mathcal O)$ plane.
For solutions belonging to different families, the integration path can pass through their common Lifshitz limit, at which the two families approach the same energy density.
Since the two endpoints have identical $g$, closing the trajectory by a vertical segment does not contribute to the integral.
The energy difference is therefore determined by the signed area enclosed by the source--response curve and the vertical segment.

This geometric interpretation is illustrated in Fig.~\ref{fig:multifold}(d).
Consider the three solutions intersected by the dashed vertical line, corresponding to the outer topological branch, the inner branch, and the outer trivial branch.
Denoting the positive geometric areas of the blue and red shaded regions by $S_+$ and $S_-$, respectively, we obtain
\begin{equation}
    \begin{aligned}
        \mathcal E_{\mathrm{inner}}
        -\mathcal E_{\mathrm{topo}}
        &=S_+,\\
        \mathcal E_{\mathrm{inner}}
        -\mathcal E_{\mathrm{triv}}
        &=S_-.
    \end{aligned}
    \label{eq:energy_signed_areas}
\end{equation}
The inner solution thus has a higher energy density than either of the two outer solutions in the configuration shown in the figure.
The energy difference between the outer branches is given by
\begin{equation}
    \mathcal E_{\mathrm{triv}}
    -\mathcal E_{\mathrm{topo}}
    =S_+-S_-.
    \label{eq:energy_area_difference}
\end{equation}
Consequently, the topological branch is thermodynamically preferred when $S_+>S_-$, whereas the trivial branch is preferred when $S_+<S_-$.
The coexistence point $g_t$, at which the two outer branches have equal energy densities, is determined by the equal-area condition
\begin{equation}
    S_+(g_t)=S_-(g_t).
    \label{eq:equal_area_condition}
\end{equation}
This construction is analogous to the Maxwell equal-area construction and allows the transition point to be determined directly from the source--response curve, without explicitly comparing the renormalized energy densities of the competing solutions.
For the more deeply folded branches, the same prescription applies, with the energy differences determined by the algebraic sum of the enclosed areas.

The folds in the UV source map are inherited by the energy density through Eq.~\eqref{eq:energy_source_response}.
Near a turning point $h_f$, one generically has $g-g_f\propto(h-h_f)^2$ and $\mathcal O-\mathcal O_f\propto h-h_f$, implying a square-root splitting of the scalar response.
Integrating $d\mathcal E=-\mathcal O\,dg$ yields
\begin{equation}
        \mathcal E_\pm(g)
        =\mathcal E_f-\mathcal O_f(g-g_f)\pm C_f|g-g_f|^{3/2}+\mathrm O((g-g_f)^2),
    \label{eq:energy_fold_local}
\end{equation}
where $C_f>0$.
The two energy branches thus meet tangentially, forming a semicubical cusp.
The successive source folds generate a hierarchy of such cusps accumulating at the Lifshitz critical solution.

To characterize the discrete scale invariance of the energy hierarchy, we subtract the critical energy and its tangent contribution,
\begin{equation}
    \widetilde{\mathcal E}
    =\mathcal E-\mathcal E_c
    +\mathcal O_c(g-g_c),
    \label{eq:reduced_energy}
\end{equation}
which satisfies $d\widetilde{\mathcal E}=-(\mathcal O-\mathcal O_c)\,dg$.
Since both $g-g_c$ and $\mathcal O-\mathcal O_c$ decrease by a factor of $e^{-2\pi\eta/\sigma}$ under the discrete rescaling $h\to e^{-2\pi\nu_1/\sigma}h$, we obtain
\begin{equation}
    \widetilde{\mathcal E}
    \left(e^{-2\pi\nu_1/\sigma}h\right)
    \simeq
    e^{-4\pi\eta/\sigma}
    \widetilde{\mathcal E}(h).
    \label{eq:energy_dsi_scaling}
\end{equation}
Consequently, the reduced energy densities at successive turning points within either solution family satisfy
\begin{equation}
    \left|
    \frac{\widetilde{\mathcal E}_{n+1}}
    {\widetilde{\mathcal E}_n}
    \right|
    \longrightarrow e^{-2\pi\eta/\sigma}.
    \label{eq:energy_fold_ratio}
\end{equation}
The energy hierarchy exhibits a scaling exponent twice that of the source and response amplitudes, reflecting the geometric fact that energy differences measure areas in the source--response plane.

\begin{figure*}[t]
	\centering
	\subfigure[]{
		\includegraphics[width=0.47\columnwidth]
		{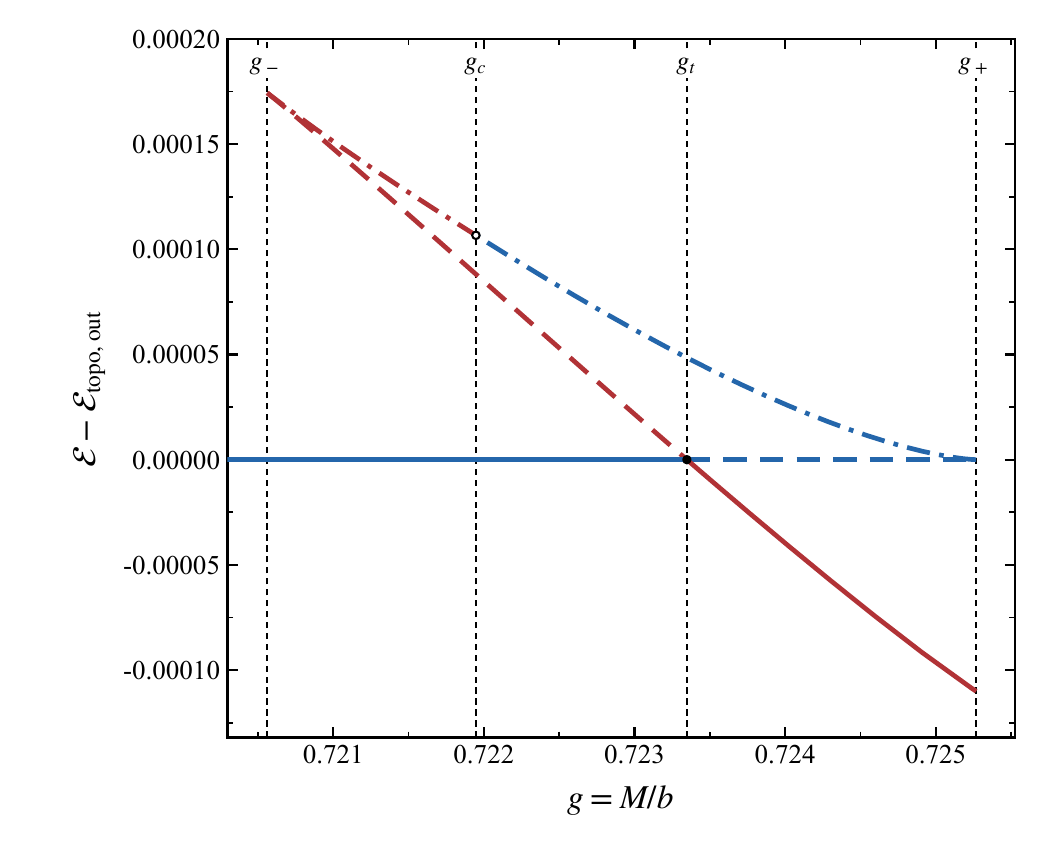}
	}
	\hfill
	\subfigure[]{
		\includegraphics[width=0.47\columnwidth]
		{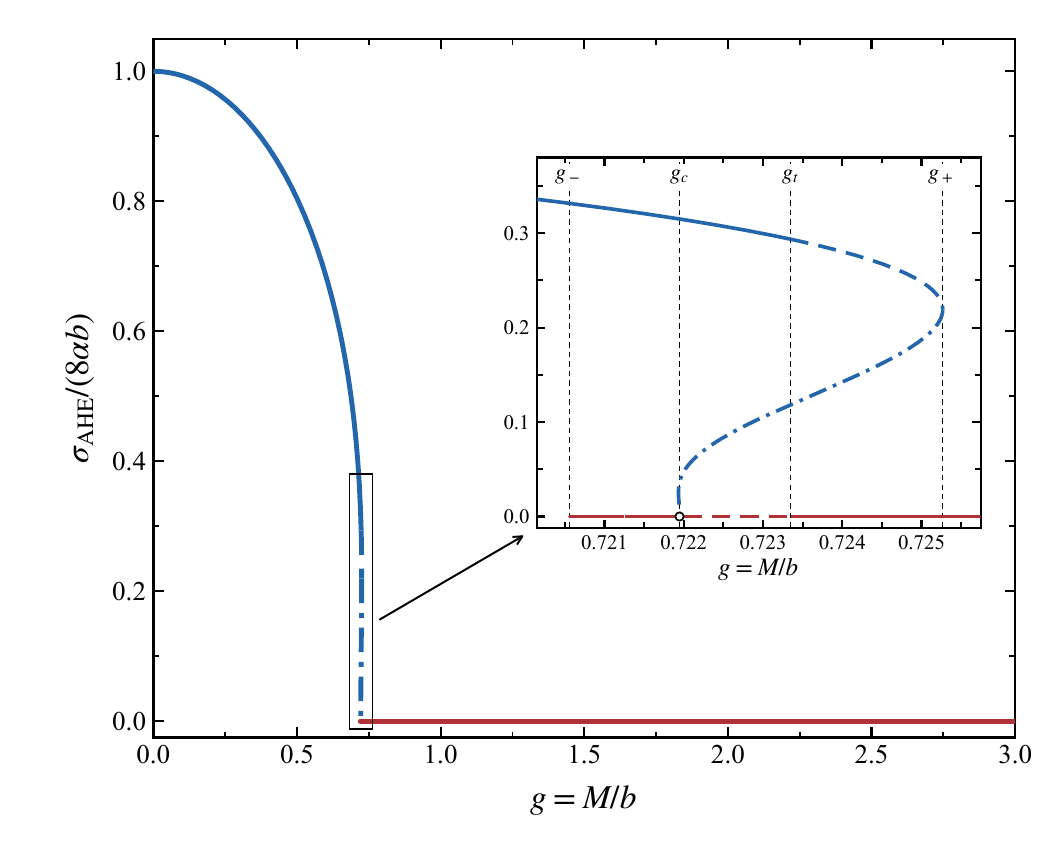}
	}
	\caption{
		First-order topological phase transition at zero temperature for P$_1$ ($q=2$, $\lambda=0.1$).
		(a) Renormalized energy density of competing solutions near the critical point, measured relative to the outer topological branch, as a function of $g=M/b$.
		(b) Normalized anomalous Hall conductivity, $\sigma_{\mathrm{AHE}}/(8\alpha b)$, as a function of $g=M/b$, with the inset magnifying the multivalued region.
		Blue and red curves represent the topological and trivial branches,
		respectively.
        Solid lines show the lowest-energy solutions found at each source, dashed lines show the subdominant continuations of the outer branches, and dash-dotted lines show the inner branches.
		The vertical dotted lines mark the Lifshitz critical value $g_c$, the first-order transition point $g_t$, and the outer turning points $g_\pm$.
	}
	\label{fig:zeroT_transition}
\end{figure*}

The outer folds produce the characteristic swallowtail structure in the renormalized energy density shown in Fig.~\ref{fig:zeroT_transition}(a).
As $g$ increases, the lowest-energy solution switches from the outer topological branch to the outer trivial branch at $g=g_t$, where their energy densities coincide.
The transition is accompanied by a discontinuity in the first derivative of the ground-state energy density,
\begin{equation}
    \left.
    \left(
        \frac{d\mathcal E_{\mathrm{triv}}}{dg}
        -
        \frac{d\mathcal E_{\mathrm{topo}}}{dg}
    \right)
    \right|_{g_t}
    =
    -\Delta\mathcal O\neq0,
    \label{eq:zeroT_energy_jump}
\end{equation}
where $\Delta\mathcal O=\mathcal O_{\mathrm{triv}}-\mathcal O_{\mathrm{topo}}$.
For $P_1$, we find $g_t\approx0.723348>g_c\approx0.721947$, with $\Delta\mathcal O\approx0.061783$.
The discontinuity in the scalar response establishes the first-order nature of the zero-temperature phase transition.

Our numerical results suggest that such a first-order transition is generic in region IV.
The equilibrium transition bypasses the Lifshitz critical solution, even though the latter continues to organize the near-critical solution families and their self-similar energy hierarchy.
The Lifshitz fixed point therefore retains its role in controlling the near-critical RG structure but no longer represents an equilibrium quantum critical point for the parameters exhibiting the first-order transition.

As the imaginary part $\sigma$ of the complex RG eigenvalues decreases, the folds and the associated energy differences become increasingly suppressed.
The resulting first-order transition can become extraordinarily weak.
Remarkably, the original parameter choice $(q,\lambda)=(1,0.1)$ of~\cite{Landsteiner2016}, corresponding to point $P_0$ in Fig.~\ref{fig:parameter_space}, also exhibits a first-order transition.
As shown in Table~\ref{tab:zeroT_coupling_comparison}, we find $g_c\approx0.744295035$ and $g_t\approx0.744295886$, separated by only $g_t-g_c\approx8.50\times10^{-7}$.
The discontinuity in the scalar response, $\Delta\mathcal O\approx9.08\times10^{-7}$, is nearly five orders of magnitude smaller than at $P_1$.
\begin{table}[htbp]
    \centering
    \small
    \renewcommand{\arraystretch}{1.30}
    \setlength{\tabcolsep}{4.5pt}
    \setlength{\abovecaptionskip}{5pt}
    \resizebox{\linewidth}{!}{%
    \begin{tabular}{@{}*{10}{c}@{}}
        \hline\hline
        & $\beta$ & $\nu_1$ & $\eta$ & $\sigma$
        & $e^{-\pi\eta/\sigma}$ & $g_c$ & $g_t$ & $g_t-g_c$
        & $\Delta\mathcal{O}$ \\
        \hline
        $P_0$ & $0.407306$ & $1.314959$ & $1.703653$ & $0.334080$
        & $1.10\times10^{-7}$ & $0.744295035$ & $0.744295886$
        & $8.50\times10^{-7}$ & $9.08\times10^{-7}$ \\
        $P_1$ & $0.729412$ & $1.200102$ & $1.864706$ & $1.074848$
        & $0.004295$ & $0.721947$ & $0.723348$ & $0.001400$
        & $0.061783$ \\
        \hline\hline
    \end{tabular}%
    }
    \caption{Near-critical RG structure and first-order transitions at
    $P_0$ and $P_1$, corresponding to $(q,\lambda)=(1,0.1)$ and $(2,0.1)$,
    respectively.}
    \label{tab:zeroT_coupling_comparison}
\end{table}

In contrast, the relevant RG eigenvalues are real in region III, and the approach to the Lifshitz fixed point is not accompanied by logarithmic spiraling.
For the parameter choices examined in this region, we find neither the corresponding hierarchy of folds nor competing branches that preempt the Lifshitz transition.
The equilibrium transition is continuous and occurs at $g_c$, with the Lifshitz critical solution governing the quantum critical behavior.

\subsection{Anomalous Hall conductivity and topological transition}
\label{subsec:zeroT_AHE}

\noindent The self-similar structure of the near-critical solution families also manifests itself in the anomalous Hall conductivity, which distinguishes the topological and trivial phases of the holographic Weyl semimetal.
We define the normalized anomalous Hall conductivity as
\begin{equation}
    \Sigma
    \equiv
    \frac{\sigma_{\mathrm{AHE}}}{8\alpha b}
    =
    \frac{A_z^{\mathrm{IR}}}{b},
    \label{eq:normalized_hall_conductivity}
\end{equation}
where $A_z^{\mathrm{IR}}$ denotes the IR limiting value of the axial gauge field.
At zero temperature, $\Sigma$ is nonzero for the topological solutions and vanishes for the trivial solutions.

For near-critical solutions belonging to the topological family, the suppression of the anomalous Hall conductivity is controlled by the RG evolution in the vicinity of the Lifshitz fixed point.
During this evolution, the axial gauge field exhibits the Lifshitz scaling behavior $A_z\propto e^{\beta \Delta s}$.
The length of the near-Lifshitz RG evolution grows as $\Delta s=-\nu_1^{-1}\ln h+\mathcal O(1)$ as the shooting parameter $h$ approaches zero.
Consequently, the normalized IR axial field scales as $e^{-\beta \Delta s}$, yielding
\begin{equation}
    \Sigma(h)\propto h^{\beta/\nu_1}.
    \label{eq:rg_hall_scaling}
\end{equation}
The anomalous Hall conductivity therefore vanishes as the topological solution approaches the Lifshitz critical solution.

Despite the monotonic leading-order dependence of $\Sigma$ on $h$, the successive folds in $g(h)$ generate a multivalued Hall conductivity, as shown in Fig.~\ref{fig:zeroT_transition}(b).
Near a nondegenerate source turning point, the Hall conductivity generically exhibits a square-root splitting,
\begin{equation}
    \Sigma_\pm(g)
    =
    \Sigma_f\pm D_f|g-g_f|^{1/2}
    +\mathrm O(|g-g_f|),
    \label{eq:hall_fold_local}
\end{equation}
where $D_f>0$.
Unlike the energy branches, which meet tangentially with a finite slope, the Hall branches meet with a vertical tangent.
The folds of the trivial solution family, however, are invisible in the Hall response since $\Sigma$ vanishes identically.

Combining Eq.~\eqref{eq:rg_hall_scaling} with the discrete rescaling of $h$, we obtain
\begin{equation}
    \Sigma\left(e^{-2\pi\nu_1/\sigma}h\right)
    \simeq
    e^{-2\pi\beta/\sigma}\Sigma(h).
    \label{eq:hall_dsi_scaling}
\end{equation}
Consequently, the Hall conductivities at successive turning points of the topological family satisfy
\begin{equation}
    \frac{\Sigma_{n+1}}{\Sigma_n}
    \longrightarrow e^{-\pi\beta/\sigma},
    \label{eq:hall_fold_ratio}
\end{equation}
in agreement with our numerical results.
The hierarchy of Hall folds thus provides a boundary transport signature of the discrete scale invariance governed by the Lifshitz fixed point.

Although the anomalous Hall conductivity of the topological solution family vanishes continuously upon approaching the Lifshitz critical solution, the equilibrium transition occurs at $g_t$, where the Hall conductivity remains finite on the preferred topological branch.
For $P_1$, the normalized Hall conductivity jumps from approximately $0.294$ to zero across $g_t$, as shown in Fig.~\ref{fig:zeroT_transition}(b).
Together with the discontinuity in the scalar response, this establishes a first-order topological quantum phase transition.
By contrast, in region III, the equilibrium Hall conductivity vanishes continuously at $g_c$.

\subsection{Common scaling structure}
\noindent It is instructive to collect the scaling relations obtained in this and the previous sections in terms of the crossover scale $\Lambda_*$. 
At successive source turning points within either family, the ratio of the crossover scales tends to $e^{-\pi/\sigma}$. 
The different observables carry different powers of this scale, as summarized in Table~\ref{tab:zeroT_scaling_hierarchy}. 
Their common discrete scale factor originates from the oscillatory RG evolution.
\begin{table}[htbp]
    \centering
    \small
    \renewcommand{\arraystretch}{1.18}
    \begin{tabular}{lcc}
        \hline\hline
        Quantity & Leading scale dependence & Successive-fold ratio \\
        \hline
        $\Lambda_*/b$ & $\Lambda_*/b$ & $e^{-\pi/\sigma}$ \\
        $h$ & $(\Lambda_*/b)^{\nu_1}$ & $e^{-\pi\nu_1/\sigma}$ \\
        $|g-g_c|$ & $(\Lambda_*/b)^\eta$ & $e^{-\pi\eta/\sigma}$ \\
        $|\mathcal O-\mathcal O_c|$ & $(\Lambda_*/b)^\eta$ & $e^{-\pi\eta/\sigma}$ \\
        $|\widetilde{\mathcal E}|$ & $(\Lambda_*/b)^{2\eta}$ & $e^{-2\pi\eta/\sigma}$ \\
        $\Sigma$ (topological family) & $(\Lambda_*/b)^\beta$ & $e^{-\pi\beta/\sigma}$ \\
        \hline\hline
    \end{tabular}
    \caption{Asymptotic scaling near the Lifshitz critical solution in region IV.
    The ratios compare nonzero magnitudes at successive source turning points within the same family.}
    \label{tab:zeroT_scaling_hierarchy}
\end{table}

We have thus found that the Lifshitz scaling geometry and its RG spectrum determine the hierarchies of the near-critical solutions in several different boundary quantities, even when the Lifshitz critical solution itself is not thermodynamically preferred.

\section{Finite-temperature phase structure}\label{sec:finiteT}

\noindent  {At zero temperature, the competition between the topological and trivial solutions in region IV can lead to a first-order quantum phase transition, while the Lifshitz fixed point governs the scaling hierarchy of the full solution families. As we have seen in section~\ref{sec:zeroT}, the successive levels of this hierarchy are associated with progressively lower crossover energy scales. At finite temperature, the thermal contribution to the free energy modifies the competition between the solutions, and the black brane horizon limits the range of energy scales over which the zero-temperature RG evolution can take place. It is then interesting to investigate both the fate of the first-order transition and the extent to which the discrete scaling structure survives at finite temperature.

We first examine the relation between the finite- and zero-temperature RG flows. This will allow us to understand why the Lifshitz fixed point remains important for the low-temperature solutions, even though the IR boundary conditions are now imposed at a horizon. We then study the finite-temperature phase diagram and the critical behavior at the endpoint of the first-order transition. Finally, we investigate the additional structures in the low-temperature solution space and their relation to the zero-temperature Lifshitz RG spectrum. We concentrate on the representative point $P_1$ with $(q,\lambda)=(2,0.1)$ in this section.}

\subsection{Holographic RG flows at finite temperature}
\label{subsec:finiteT_flows}

\noindent  {At finite temperature, the thermal state breaks Lorentz invariance in the $(t,x,y)$ directions, so the temporal and transverse spatial warp factors become independent.
In the proper radial coordinate $d\rho=dr/\sqrt{u}$, the ansatz~\eqref{eq:ansatz} takes the form
\begin{equation}
    \begin{aligned}
        ds^2&=d\rho^2-e^{2D}dt^2+e^{2B}(dx^2+dy^2)+e^{2C}dz^2,\\
        A&=A_z(\rho)\,dz,\qquad
        \Phi=\phi(\rho),\qquad V=0,
    \end{aligned}
    \label{eq:finiteT_metric}
\end{equation}
where $e^{2D(\rho)}=u(r)$, $e^{2B(\rho)}=f(r)$, and $e^{2C(\rho)}=h(r)$.
In addition to the four phase-space variables $X=(a,v_a,p,v_p)$ defined in Eq.~\eqref{eq:rg_variables}, we introduce a fifth variable
\begin{equation}
    w\equiv D'-B',
    \label{eq:finiteT_w}
\end{equation}
which measures the difference between the radial evolution of the temporal and transverse spatial warp factors.
Here primes denote derivatives with respect to $\rho$.
The axial Maxwell and scalar equations, together with the difference between the $t$ and $x$ components of the mixed-index Einstein equations, give
\begin{equation}
    \begin{aligned}
        a'&=v_a-C'a,\\
        v_a'&=2q^2ap^2-(3B'+w)v_a,\\
        p'&=v_p,\\
        v_p'&=p(m^2+q^2a^2+\lambda p^2)-Sv_p,\\
        w'&=-Sw,
    \end{aligned}
    \label{eq:finiteT_eom}
\end{equation}
where $S\equiv D'+2B'+C'=3B'+C'+w$.}

 {As in the zero-temperature analysis, the remaining metric derivatives can be determined algebraically using radially conserved quantities and the Hamiltonian constraint.
The finite-temperature generalization of the conserved quantity in Eq.~\eqref{eq:rg_first_integral} is
\begin{equation}
    Q_A=e^{D+2B+C}
    \left(C'-B'+\frac{av_a}{2}\right),
    \qquad Q_A'=0.
    \label{eq:finiteT_axial_charge}
\end{equation}
A second conserved quantity follows directly from the last equation in Eq.~\eqref{eq:finiteT_eom},
\begin{equation}
    Q_T=e^{D+2B+C}w,
    \qquad Q_T'=0.
    \label{eq:finiteT_thermal_charge}
\end{equation}
The values of both conserved quantities are fixed by horizon regularity.
Placing the horizon at $\rho=0$ and adopting the standard UV normalization, we have the near-horizon expansions
\begin{equation}
    e^D=2\pi T\rho+O(\rho^3),\qquad
    B=B_H+O(\rho^2),\qquad
    C=C_H+O(\rho^2).
\end{equation}
It follows that $w=\rho^{-1}+O(\rho)$, while $B',C',v_a=O(\rho)$.
Evaluating the conserved quantities at the horizon gives
\begin{equation}
    Q_A=0,\qquad
    Q_T=2\pi T e^{2B_H+C_H}
    =\frac12 T s_{\mathrm{ent}},
    \label{eq:finiteT_horizon_charges}
\end{equation}
where $s_{\mathrm{ent}}=4\pi e^{2B_H+C_H}$ is the entropy density in our normalization $2\kappa^2=1$.
Since $Q_A=0$ throughout the exterior of the horizon, we obtain
\begin{equation}
    C'=B'-\frac{av_a}{2},\qquad
    D'=B'+w.
    \label{eq:finiteT_warp_relations}
\end{equation}
The remaining metric derivative $B'$ can be determined from the radial Hamiltonian constraint
\begin{equation}
    S^2-D'^2-2B'^2-C'^2
    =12+v_p^2+\frac{v_a^2}{2}-V_s-q^2a^2p^2,
    \label{eq:finiteT_hamiltonian}
\end{equation}
where $V_s=m^2p^2+\lambda p^4/2$.
Substituting Eq.~\eqref{eq:finiteT_warp_relations} into this constraint yields a quadratic equation for $B'$.
Choosing the root compatible with the UV AdS asymptotics, we can express all three metric derivatives algebraically in terms of the phase-space variables $X_T=(a,v_a,p,v_p,w)$, as detailed in Appendix~\ref{app:thermal-rg:equations}.
Equation~\eqref{eq:finiteT_eom} thus constitutes a five-dimensional autonomous system.

We note that the four-dimensional subspace $w=0$ is invariant under radial evolution.
On this subspace, Eq.~\eqref{eq:finiteT_eom} reduces exactly to the zero-temperature RG system~\eqref{eq:rg_rho}.
Consequently, all fixed points of the zero-temperature system remain fixed points of the extended five-dimensional system.}

 {At the UV AdS fixed point, $X_{\mathrm{UV}}=(0,0,0,0,0)$, the thermal perturbation decouples from the matter fields at linear order.
Since $S/B'=4$, the additional eigenvalue and its corresponding eigenvector are
\begin{equation}
    \nu_T^{\mathrm{UV}}=-4,\qquad
    \mathbf e_T^{\mathrm{UV}}=(0,0,0,0,1)^{\mathsf T}.
    \label{eq:finiteT_UV_thermal_mode}
\end{equation}
Using the conserved quantity $Q_T$ and the UV asymptotics $D,C\to B=s$, we obtain
\begin{equation}
    w(s)=\frac{1}{2}Ts_{\mathrm{ent}}e^{-4s}[1+o(1)],
    \qquad s\to+\infty.
    \label{eq:finiteT_UV_w}
\end{equation}
Lowering the temperature suppresses the amplitude of the thermal perturbation, allowing the RG flow to remain close to the zero-temperature subspace over a longer RG interval.
For $g$ sufficiently close to $g_c$, the flow can therefore approach the Lifshitz fixed point before thermal effects become significant.}

We next examine how the additional thermal degree of freedom affects the RG spectrum of the Lifshitz fixed point.
At this fixed point, $w_*=0$, $D'_* = B'_*$, and $C'_*=\beta B'_*$.
Using the logarithmic RG scale $s=B$, the linearized equation for the thermal perturbation reads
\begin{equation}
    \frac{d\delta w}{ds}
    =-\frac{S_*}{B'_*}\delta w
    =-(3+\beta)\delta w.
    \label{eq:finiteT_linear_w}
\end{equation}
The Jacobian $J_T$ of the extended RG system therefore has the block-triangular form
\begin{equation}
    J_T=
    \begin{pmatrix}
        J & \boldsymbol{j}^{\mathsf T}\\
        \boldsymbol{0} & -(3+\beta)
    \end{pmatrix},
    \qquad
    \boldsymbol{j}=
    \frac{1}{(3+\beta)B'_*}
    \begin{pmatrix}
        \dfrac{\beta+2}{3}a_* & -v_{a*} & 0 & 0
    \end{pmatrix},
    \label{eq:finiteT_jacobian}
\end{equation}
where $J$ is the zero-temperature Jacobian given in Eq.~\eqref{eq:rg_lifshitz_jacobian}.
The four zero-temperature eigenvalues are thus unchanged, while the thermal perturbation introduces an additional IR-relevant eigenvalue.
In region IV, the extended RG spectrum is
\begin{equation}
    \operatorname{Spec}(J_T)
    =\{\nu_1,\nu_2,-\eta+i\sigma,-\eta-i\sigma,\nu_T\},
    \qquad \nu_T=-(3+\beta)=-2\eta.
    \label{eq:finiteT_Lifshitz_spectrum}
\end{equation}
Since $\nu_2<\nu_T<-\eta$, the oscillatory modes remain the slowest decaying perturbations along the outward flow near the Lifshitz fixed point.
This explains how the zero-temperature scaling structure can persist at sufficiently low temperatures.

 {As the RG flow proceeds toward the IR, the thermal perturbation grows and eventually drives the solution away from the Lifshitz scaling regime.
For regular black-brane solutions, the flow terminates at the nonextremal horizon, where $w\sim1/\rho$ diverges as $\rho\to0^+$.
To represent the horizon at a finite position in phase space, we introduce the compactified variable $y_T=w/(1+w)$, which maps the horizon to $y_T=1$ and the zero-temperature subspace to $y_T=0$.
Since $B'$ vanishes at the horizon, we also replace $s=B$ with a new radial flow parameter $\xi$ defined by
\begin{equation}
    \frac{d}{d\xi}=(1-y_T)\frac{d}{d\rho}.
    \label{eq:finiteT_flow_parameter}
\end{equation}
Near the horizon, $1-y_T\sim\rho$, so that $\xi\sim\ln\rho$ and the horizon corresponds to $\xi\to-\infty$.

Once the coordinate normalizations and overall scale are fixed, horizon regularity leaves two independent shooting parameters,
\begin{equation}
    a_H=a(r_h),
    \qquad p_H=\phi(r_h).
    \label{eq:finiteT_horizon_data}
\end{equation}
As shown in Appendix~\ref{app:thermal-rg:horizon}, these data parametrize a two-dimensional subspace of horizon fixed points in the regularized five-dimensional phase space, characterized by $y_T=1$ and $v_a=v_p=0$.
Linearizing the RG equations with respect to $\xi$ about any point on this subspace yields the eigenvalues $\{0,0,-1,-1,1\}$.
The two zero modes are tangent to the subspace, while the two negative modes are excluded by horizon regularity.
The single positive eigenvalue therefore determines a unique regular outgoing RG trajectory into the black-brane exterior for each choice of $(a_H,p_H)$.}

\begin{figure}[!htbp]
    \centering
    \includegraphics[width=0.95\textwidth]{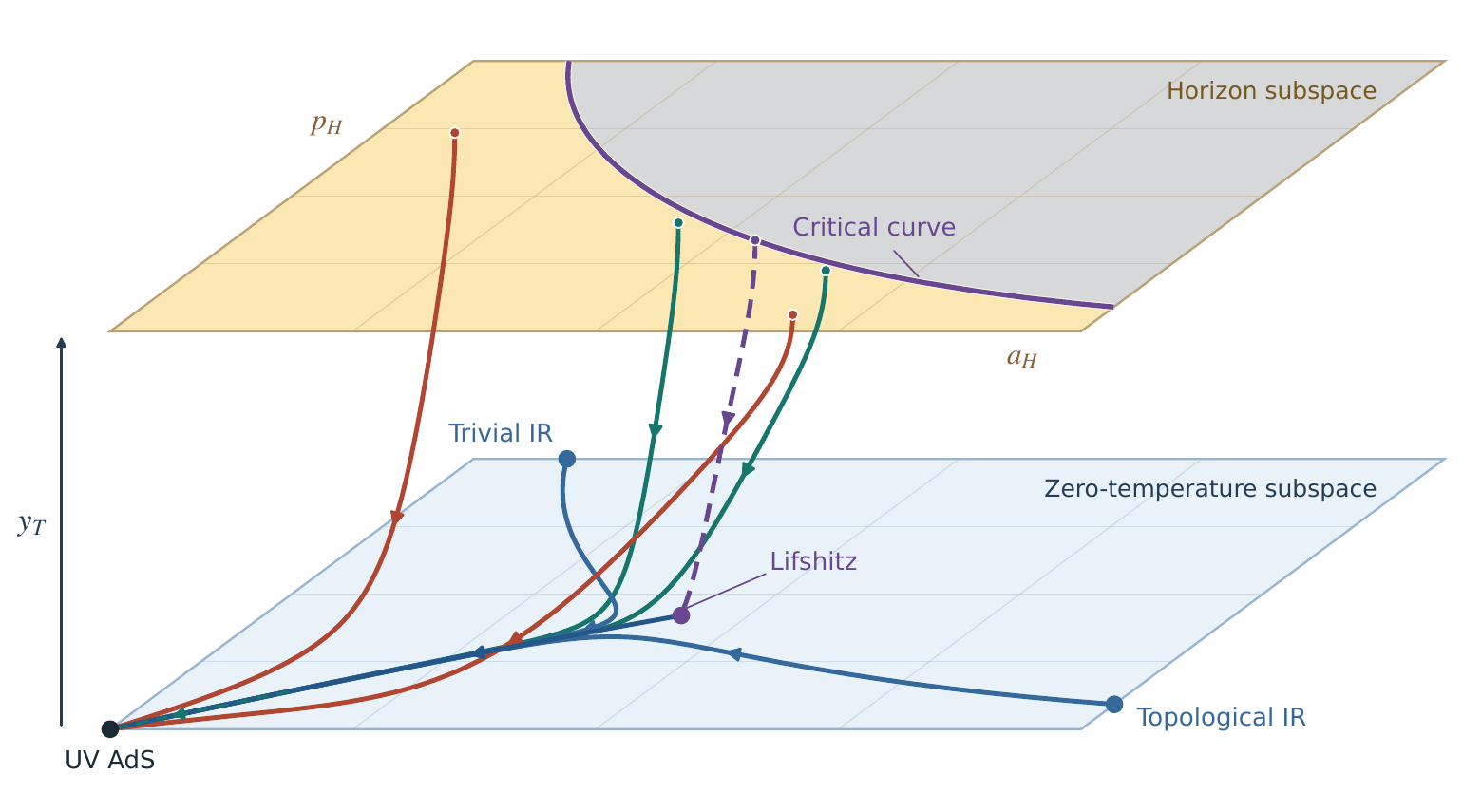}
    \caption{Schematic RG flows in the compactified phase space.
    The upper plane represents the horizon subspace at $y_T=1$, parametrized by $(a_H,p_H)$.
    The solid purple curve separates horizon data leading to the UV AdS fixed point (yellow region) from those leading to a curvature singularity (gray region).
    Trajectories originating on this critical curve asymptotically approach the Lifshitz fixed point, as illustrated by the dashed purple curve.
    The green and red curves represent low- and high-temperature RG flows, respectively, with the former exhibiting an extended regime of Lifshitz scaling.
    The lower plane represents the invariant zero-temperature subspace at $y_T=0$, where the blue curves depict zero-temperature RG flows from the topological AdS, trivial AdS, and Lifshitz IR geometries to the common UV AdS fixed point.
    Arrows indicate the direction of outward radial evolution.}
    \label{fig:finiteT_RG_flow}
\end{figure}

 {Figure~\ref{fig:finiteT_RG_flow} shows how the horizon data determine the outward RG flows.
Trajectories from the yellow region reach UV AdS, while those from the gray region encounter a curvature singularity at finite proper distance from the horizon.
Trajectories originating on the purple curve separating these regions approach the Lifshitz fixed point and never reach UV AdS.
At high temperatures, the red trajectories originate near the origin of the $(a_H,p_H)$ plane at $y_T=1$ and reach UV AdS without an extended regime of Lifshitz scaling.
As the horizon data approach the purple critical curve from the regular side, the temperature decreases and the corresponding green trajectories spend an increasingly long RG interval near the Lifshitz fixed point before reaching UV AdS.
Thus the replacement of the IR scaling geometry by a horizon does not eliminate the role of the Lifshitz fixed point in organizing the neighboring solutions. 
At low temperatures it governs the RG evolution above the thermal scale, just as it governs the intermediate scaling regime of the zero-temperature AdS solutions.}

\subsection{Finite-temperature phase diagram}
\label{subsec:finiteT_phase_diagram}
\begin{figure}[htbp]
	\centering
	\subfigure[]{
		\includegraphics[width=0.47\columnwidth]{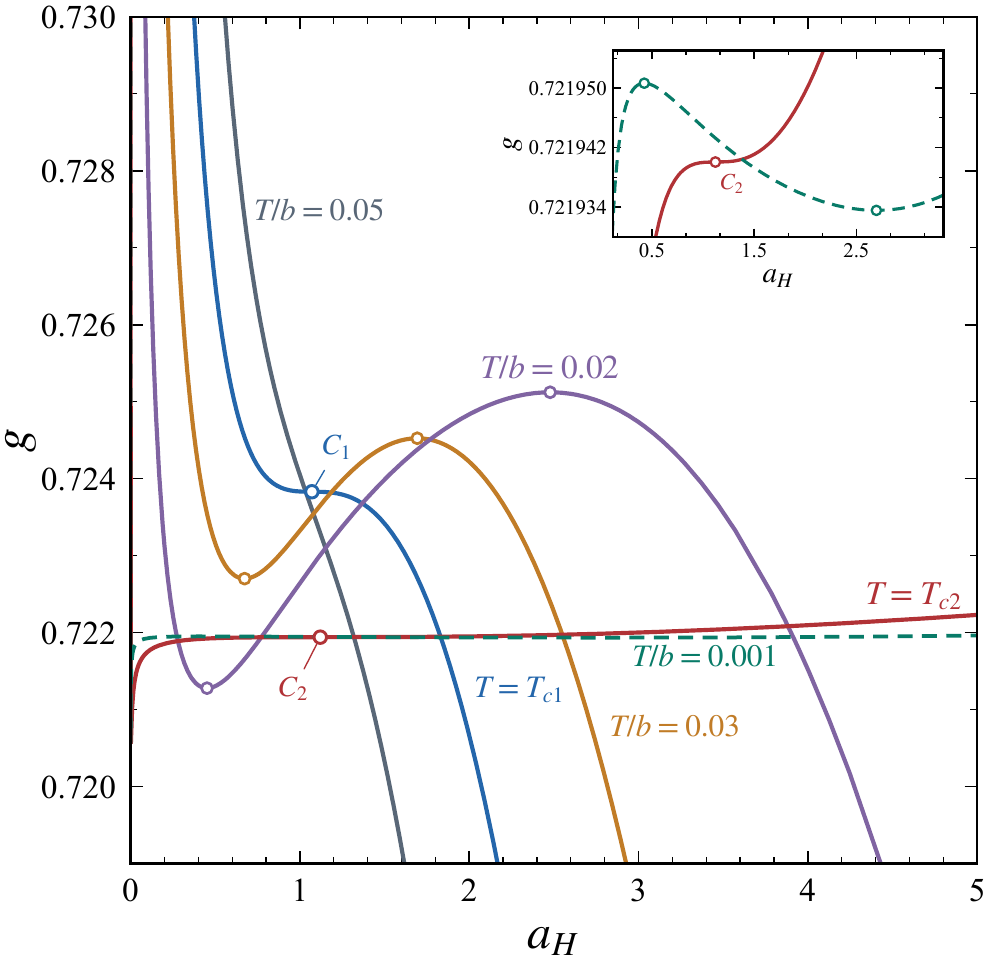}
	}
	\hfill
	\subfigure[]{
		\includegraphics[width=0.47\columnwidth]{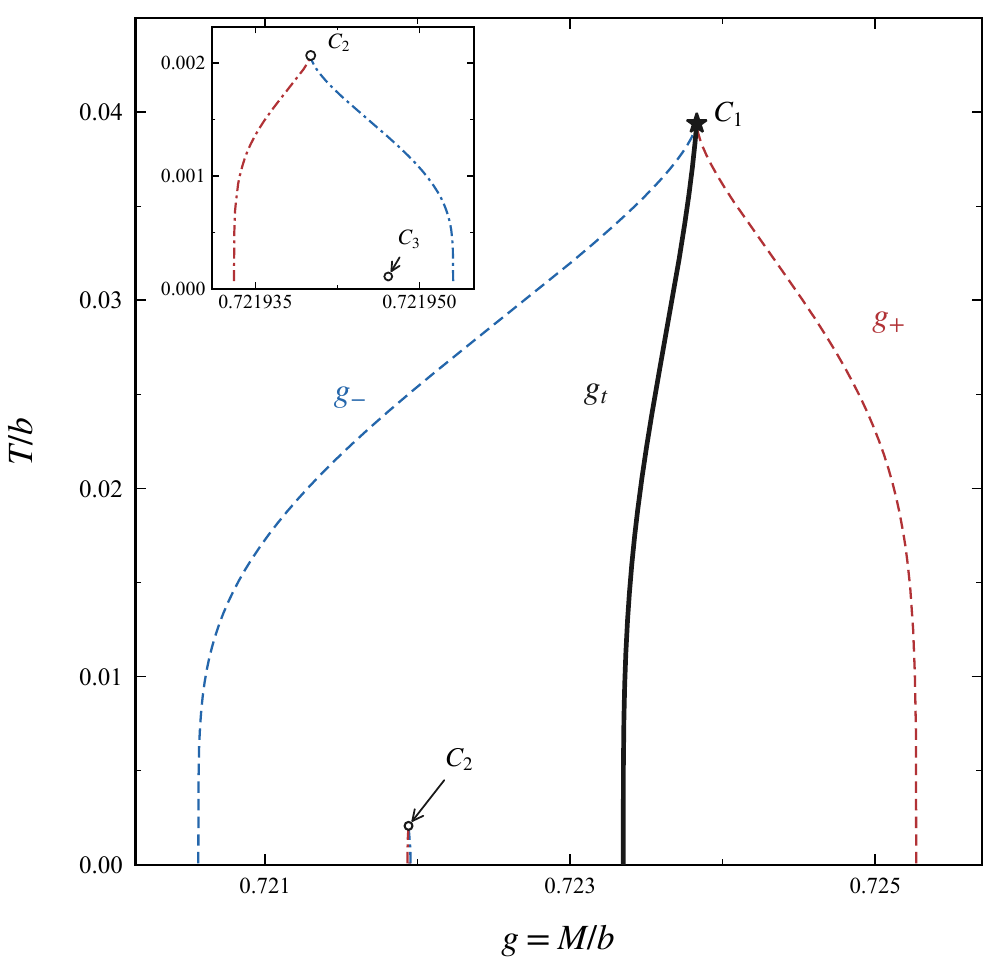}
	}
	\caption{
		Finite-temperature phase structure for $P_1$ ($q=2$, $\lambda=0.1$).
        (a) The UV source $g=M/b$ as a function of the horizon axial-field variable $a_H$ at selected temperatures.
        Open circles mark the turning points and their mergers at the cusp temperatures $T_{c1}$ and $T_{c2}$, corresponding to $C_1$ and $C_2$, respectively.
        The inset magnifies the vicinity of $C_2$, resolving the additional pair of folds at $T/b=0.001$.
        (b) Phase diagram in the $(M/b,T/b)$ plane.
        The dashed blue and red curves denote the outer spinodals $g_-(\tau)$ and $g_+(\tau)$, respectively, while the solid black curve represents the equal-free-energy coexistence line $g_t(\tau)$.
        The coexistence line terminates at the thermal critical endpoint $C_1$, where the two outer spinodals merge.
        The inset reveals the nested fold structures at lower temperatures, including the additional cusps $C_2$ and $C_3$.
	}
	\label{fig:finiteT_phase_structure}
\end{figure}

\noindent We now investigate how the competition between the solutions evolves at finite temperature. For each regular black-brane solution, matching to the UV AdS boundary determines the mass deformation $M$, axial source $b$, and temperature $T$. After using the overall scaling symmetry and fixing $b>0$, the two independent horizon parameters determine the two dimensionless boundary parameters,
\begin{equation}
    (a_H,\phi_H)\longmapsto(g,\tau),
    \qquad g=\frac{M}{b},\quad \tau=\frac{T}{b}.
    \label{eq:finiteT_source_map}
\end{equation}
To compare solutions at a given temperature, we vary $a_H$ while adjusting $\phi_H$ to keep $\tau$ fixed. This defines the isothermal source map $g(a_H;\tau)$ on the branches under consideration. As shown in Fig.~\ref{fig:finiteT_phase_structure}(a), the map develops turning points at sufficiently low temperatures. A given value of $g$ within the folded region can correspond to several regular solutions with different horizon data at the same temperature. In this sense the multivalued structure found at zero temperature persists in the finite-temperature solutions.

The thermodynamically preferred solution is determined by minimizing the renormalized free-energy density $\mathcal{W}=\Omega/b^4$.
The finite-temperature phase diagram is illustrated in Fig.~\ref{fig:finiteT_phase_structure}(b).
The two outer turning points of the isothermal source map $g(a_H;\tau)$ trace out the spinodal curves $g_-(\tau)$ and $g_+(\tau)$ in the $(g,\tau)$ plane, which delimit the region in which the inner branch exists.
The coexistence curve $g_t(\tau)$ is determined by the equality of the free energies of the two competing outer branches and thus represents the first-order phase transition curve, across which the scalar response changes discontinuously,
\begin{equation}
    \Delta\mathcal{W}(g_t,\tau)=0,
    \qquad
    \Delta\mathcal{O}
    =-\left.\partial_g\Delta\mathcal{W}\right|_{\tau}
    \ne0.
    \label{eq:finiteT_transition}
\end{equation}
As the temperature increases, the region bounded by the two outer spinodals shrinks until they merge at a thermal critical endpoint, where the first-order transition curve terminates and the discontinuity in the scalar response vanishes.
Above this endpoint, the first-order transition is replaced by a smooth crossover.
For $P_1$ ($q=2$, $\lambda=0.1$), the first-order transition curve extends continuously from the zero-temperature transition point $g_t\approx0.723348$ and terminates at the thermal critical endpoint $(\tau_e,g_e)\simeq(0.0394037,\,0.7238296)$.

\begin{figure}[!htbp]
	\centering
	\subfigure[]{
		\includegraphics[width=0.47\columnwidth]{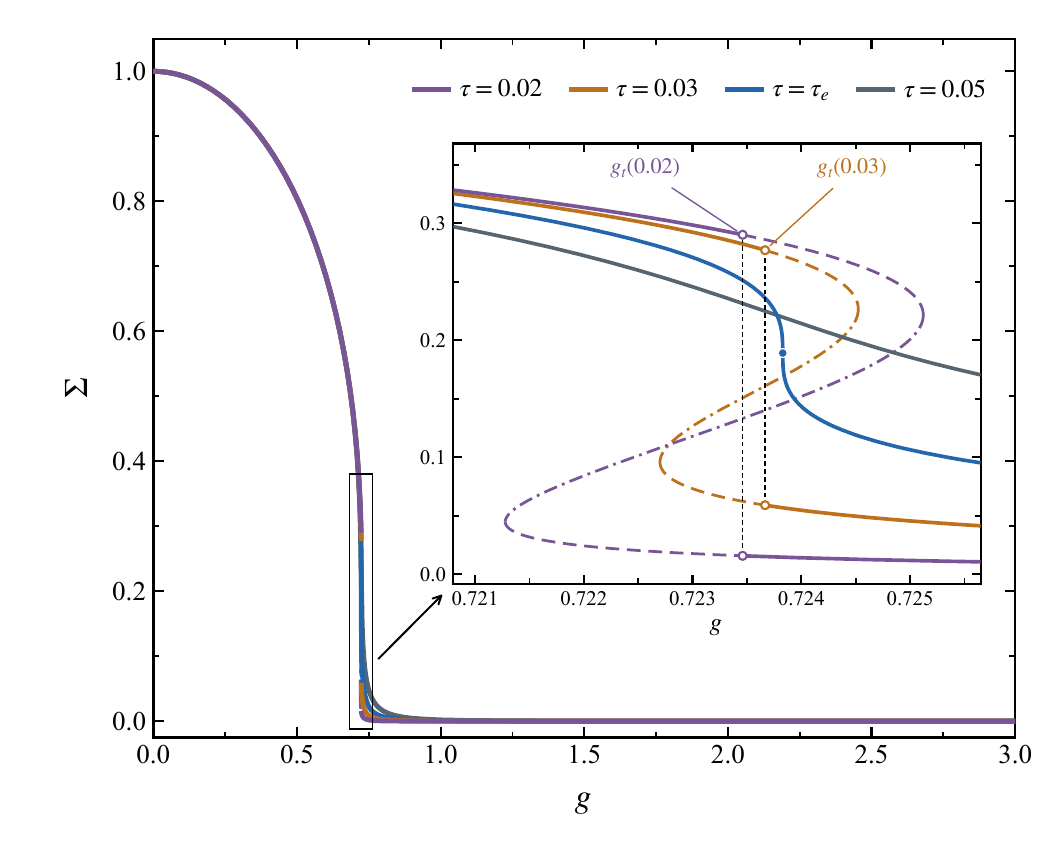}
	}
	\hfill
	\subfigure[]{
		\includegraphics[width=0.47\columnwidth]{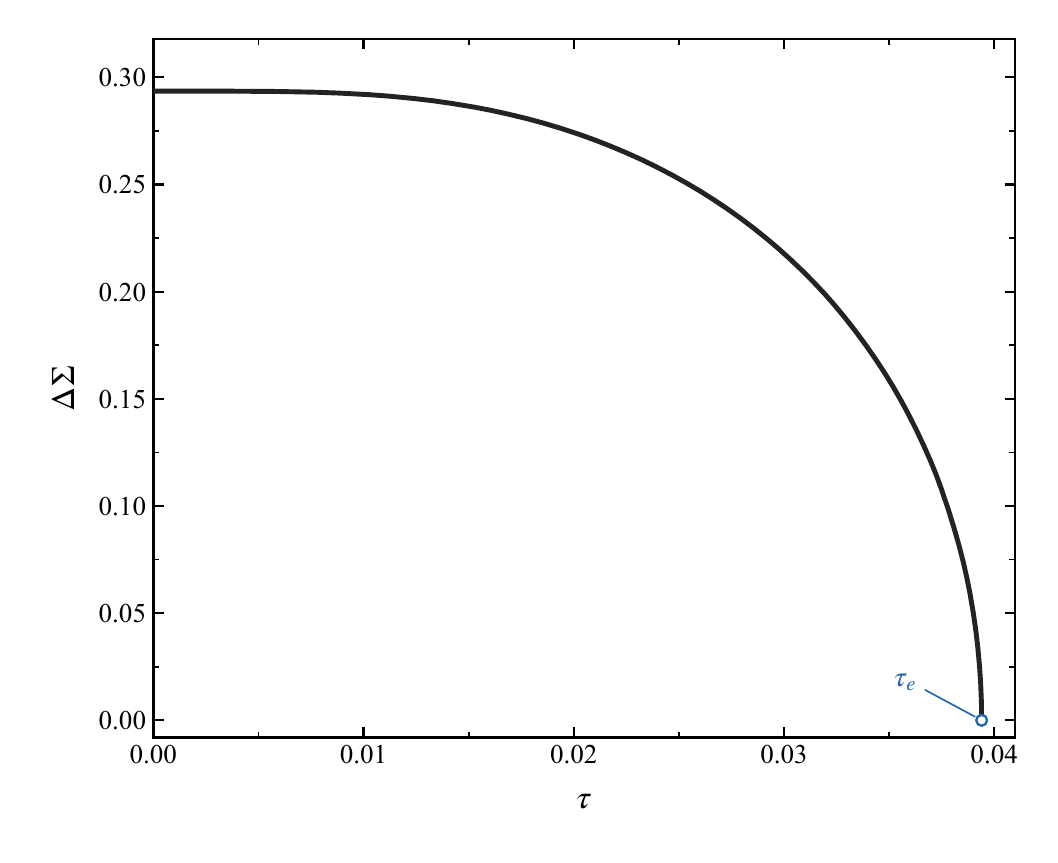}
	}
    \caption{Finite-temperature anomalous Hall response at $P_1$.
    (a) Normalized Hall conductivity $\Sigma=A_z(r_h)/b$ as a function of $g$ below, near, and above $\tau_e$, with the coexistence value $g_t(\tau)$ indicated on subcritical isotherms.
    (b) Magnitude of the Hall discontinuity $\Delta\Sigma$ along the coexistence line as $\tau$ approaches $\tau_e$ from below.}
    \label{fig:finiteT_AHE}
\end{figure}

 {The transport properties of the finite-temperature solutions are also of interest in view of the discontinuous anomalous Hall response found at zero temperature. 
The black-brane horizon cuts off the IR evolution of the axial gauge field, leaving a nonzero Hall response even on the large-$g$ side.
According to Eq.~\eqref{eq:AHE}, the normalized Hall conductivity is given by
\begin{equation}
    \Sigma=\frac{\sigma_{\mathrm{AHE}}}{8\alpha b}
    =\frac{A_z(r_h)}{b}
    =\frac{a_H\sqrt{h(r_h)}}{b}.
    \label{eq:finiteT_Hall}
\end{equation}
Figure~\ref{fig:finiteT_AHE} shows $\Sigma(g)$ along representative isotherms and its discontinuity $\Delta\Sigma$ along the coexistence line.
Above the critical endpoint, the Hall response exhibits a smooth crossover from a sizable to a strongly suppressed value as $g$ increases.
Below the critical endpoint, however, $\Sigma$ undergoes a discontinuous jump between two nonzero values at the first-order transition.
The jump approaches its zero-temperature value of approximately $0.294$ as $\tau\to0$ and vanishes as the two competing solutions merge at the endpoint $C_1$.}

\subsection{Critical behavior near the thermal endpoint}
\label{subsec:finiteT_endpoint}

\noindent The merger of the two outer spinodals is locally described by a cusp in the source map.
At the critical endpoint $(a_{H,e},\tau_e)$, the source map satisfies the cusp conditions
\begin{equation}
    \partial_{a_H}g=\partial_{a_H}^2g=0,
    \qquad
    \partial_{a_H}^3g\ne0,
    \qquad
    \partial_\tau\partial_{a_H}g\ne0.
    \label{eq:thermal_cusp_conditions}
\end{equation}
Taking $a_H$ as a local order parameter, we introduce the shifted variables
\begin{equation}
    \delta a_H=a_H-a_{H,e},\qquad
    \delta\tau=\tau-\tau_e,\qquad
    \delta g=g-g_0(\tau),
\end{equation}
where $g_0(\tau)=g(a_{H,e};\tau)$.
The cusp conditions eliminate the linear and quadratic terms in $\delta a_H$ at $\tau=\tau_e$, so that the leading-order Taylor expansion of the source map takes the form
\begin{equation}
    \delta g
    =-c_1\delta\tau\,\delta a_H
    -c_3(\delta a_H)^3+\cdots,
    \label{eq:thermal_cusp_normal_form}
\end{equation}
where $c_1$ and $c_3$ are both positive.
This equation can be regarded as the stationary condition of the Landau effective potential
\begin{equation}
    \mathcal{V}
    =\mathcal{V}_0
    +\delta g\,\delta a_H
    +\frac{c_1}{2}\delta\tau(\delta a_H)^2
    +\frac{c_3}{4}(\delta a_H)^4
    +\cdots.
    \label{eq:thermal_landau_potential}
\end{equation}
Below the critical temperature, the potential admits two local minima separated by a local maximum in the multibranch region.
The coexistence curve corresponds to the degeneracy of the two minima, while the spinodal curves correspond to the mergers of a local minimum with the intervening maximum.
All three stationary points merge at the critical endpoint.

The finite-temperature solution space, however, contains a considerably richer structure than that of a single Landau cusp.
As the temperature decreases, additional pairs of folds emerge in the source map, giving rise to a hierarchy of nested cusps in the $(g,\tau)$ plane.
For $P_1$ ($q=2$, $\lambda=0.1$), we find three successive cusp temperatures,%
\footnote{The cusp temperatures in Eq.~\eqref{eq:thermal_cusp_hierarchy} are rounded for presentation.
The logarithmic temperature ratios quoted below are evaluated using the unrounded numerical values.}
\begin{equation}
 \tau_1=\tau_e\approx0.039404,\qquad
    \tau_2 \approx 0.002064,\qquad
    \tau_3 \approx 0.000111,
 \label{eq:thermal_cusp_hierarchy}
\end{equation}
corresponding to the cusps $C_1$, $C_2$, and $C_3$ in Fig.~\ref{fig:finiteT_phase_structure}(b).

The emergence of this hierarchy can be understood from the RG flows near the zero-temperature Lifshitz fixed point.
As the temperature decreases, the horizon data of the near-critical solutions approach the critical curve in the horizon parameter space, and the corresponding RG trajectories spend an increasingly long logarithmic radial interval near the Lifshitz fixed point.
The complex RG modes consequently accumulate a larger oscillation phase, giving rise to successive folds in the UV source map and the associated hierarchy of thermal cusps.

Since successive cusp levels correspond to additional half-periods of the underlying logarithmic oscillation, their characteristic temperatures are expected to satisfy the asymptotic scaling relation
\begin{equation}
	\frac{\tau_{n+1}}{\tau_n}
	\longrightarrow e^{-\pi/\sigma},
	\label{eq:thermal_dsi_scaling}
\end{equation}
For $P_1$, the imaginary part $\sigma\approx 1.074848$ of the Lifshitz RG eigenvalues gives a predicted half-period of $\pi/\sigma\approx 2.922825$.
Numerically, we obtain
\begin{equation}
    \log\frac{\tau_1}{\tau_2}\approx 2.948988,
    \qquad
    \log\frac{\tau_2}{\tau_3}\approx 2.923470.
\end{equation}
The improving agreement with the predicted half-period at lower temperatures provides evidence that the thermal cusp hierarchy inherits the discrete scale invariance of the near-critical RG flow at zero-temperature.

The inner cusps, however, lie on thermodynamically subdominant branches, as we find competing solutions with identical boundary sources but lower free energies.
Thus, only the outermost cusp terminates the equilibrium first-order transition curve.

Geometric temperature hierarchies and the IR truncation of self-similar spirals have previously been observed in holographic systems with IR BF-bound violations \cite{Iqbal2015} and probe-brane systems at finite baryon density \cite{Kobayashi2007}, respectively.
In our model, the local structure of each cusp is described by Landau theory, whereas the discrete scaling hierarchy of cusp temperatures is governed by the complex Lifshitz RG eigenvalues.

\section{Conclusion and Discussions}\label{sec:discussion}

\noindent In this work, we have uncovered hidden first-order quantum phase transitions and discrete scale invariance in the holographic Weyl semimetal.
The emergence of complex relevant eigenvalues at the Lifshitz fixed point gives rise to multiple competing solutions and a first-order transition that preempts the continuous transition associated with the Lifshitz critical solution.
Nevertheless, the Lifshitz RG spectrum continues to govern the self-similar hierarchy of source folds and anomalous Hall conductivities.
Its influence persists at finite temperature, despite the truncation of the IR flow by the horizon.
The zero-temperature first-order transition extends into a coexistence line terminating at a critical endpoint, while additional nested cusps emerge at lower temperatures, with their geometric hierarchy consistent with the zero-temperature Lifshitz spectrum.

Our results also raise an important question concerning the relation between anomalous Hall transport and the topology of fermionic excitations.
In a companion study~\cite{HWSMFermionTopology}, we investigate the fermionic topology using the topological Hamiltonian constructed from the probe-fermion Green's function.
For vanishing bulk fermion mass, topological charges are carried by threshold singularities rather than quasiparticle poles, with their momentum-space separation proportional to the anomalous Hall conductivity. These singularities disappear discontinuously across the first-order transition without merging.
For nonzero fermion mass, the fermionic topological transition need not coincide with the Hall transition, and Weyl nodes can annihilate either directly or through the intermediate creation of an additional pair of nodes.

More generally, our results demonstrate that an IR fixed point can organize the near-critical phase structure even when it is not realized as an equilibrium critical state.
It would be interesting to investigate whether similar hidden first-order transitions and discrete scaling hierarchies arise in other holographic topological semimetals admitting anisotropic IR scaling solutions, such as holographic nodal-line semimetals~\cite{LiuSun2018Nodal,LiuWu2021} and Weyl-$Z_2$ semimetals~\cite{Ji2021WeylZ2}.
Another promising direction is to explore how the underlying RG structure manifests itself in nonequilibrium dynamics and transport phenomena.
In particular, the coexistence of competing phases and the hierarchy of near-critical solutions may lead to distinctive relaxation dynamics, hysteresis under time-dependent driving, and novel scaling behavior in dynamical response functions.
We leave these questions for future investigations.

\section*{Acknowledgement}

We thank Xiantong Chen, Karl Landsteiner, and Yan Liu for helpful discussions. 
This work was supported by the National Natural Science Foundation of China (Grant Nos. 12505053, 12575068, 12405078). 

During the preparation of this work, the authors used AI tools to assist with code development, numerical calculations, and manuscript editing.
The authors take responsibility for the content of this work.

\appendix

\section{Linearized IR deformations of the AdS solutions}
\label{app:ads_ir_deformations}

In this appendix, we analyze the linearized radial evolution around the topological and trivial AdS solutions and identify the regular IR deformations that parametrize the corresponding solution families.
For a reference solution $X_0(s)$ of the autonomous system~(\ref{eq:rg_autonomous}), the linearized equation for a perturbation $\delta X(s)$ is
\begin{equation}
	\frac{d\delta X}{ds}=J(s)\delta X,
	\qquad
	J_{ij}(s)=
	\left.
	\frac{\partial(F_i/B')}{\partial X_j}
	\right|_{X=X_0(s)}.
	\label{eq:app_general_linearization}
\end{equation}
For a finite fixed point, $X_0(s)=X_*$ and $F_i(X_*)=0$, the Jacobian reduces to the constant matrix
\begin{equation}
	J_{ij}
	=\frac{1}{B'(X_*)}
	\left.
	\frac{\partial F_i}{\partial X_j}
	\right|_{X=X_*}.
	\label{eq:app_fixed_point_J}
\end{equation}
Since the IR corresponds to $s\to-\infty$, eigenmodes with positive (negative) real parts of their eigenvalues are IR irrelevant (relevant).
For a reference solution represented by a nonconstant trajectory, however, the Jacobian generally depends on $s$, and the regular deformations must be identified by solving the corresponding linearized evolution equations.

\subsection{Topological AdS endpoint}
\label{app:topological_ads}

The exact topological AdS solution satisfies $B'=C'=1$, $\phi=0$, and $A_z=a_0$ with $a_0$ a constant.
In the phase space \eqref{eq:rg_variables}, it is represented by the invariant trajectory
\begin{equation}
	X_{\mathrm{top}}(s)=(\bar a(s),0,0,0),
	\qquad
	\bar a(s)=a_0e^{-s}.
	\label{eq:app_topological_orbit}
\end{equation}
Evaluating Eq.~(\ref{eq:app_general_linearization}) along this trajectory gives
\begin{equation}
	J_{\mathrm{top}}(s)=
	\begin{pmatrix}
		-1&1+\bar a^2/2&0&0\\
		0&-3&0&0\\
		0&0&0&1\\
		0&0&m^2+q^2\bar a^2&-4
	\end{pmatrix}.
	\label{eq:app_topological_J}
\end{equation}
The axial and scalar sectors decouple at linear order.
The eigenvalues of $J_{\mathrm{top}}(s)$ are
\begin{equation}
	\begin{aligned}
		\nu_{a,1}&=-1,\qquad
		\nu_{a,2}=-3,\\
		\nu_{p,\pm}(s)
		&=-2\pm\sqrt{4+m^2+q^2\bar a^2(s)}.
	\end{aligned}
	\label{eq:app_topological_spectrum}
\end{equation}
Unlike the eigenvalues at a finite fixed point, the scalar eigenvalues depend explicitly on the RG scale and cannot be directly interpreted as constant IR scaling exponents.

The linearized equations in the axial sector read
\begin{equation}
	\begin{aligned}
		\frac{d\delta a}{ds}
		&=-\delta a+
		\left(1+\frac{\bar a^2}{2}\right)\delta v_a,\\
		\frac{d\delta v_a}{ds}
		&=-3\delta v_a.
	\end{aligned}
	\label{eq:app_topological_axial_linearized}
\end{equation}
The second equation gives $\delta v_a\propto e^{-3s}$, which diverges toward the IR and is therefore excluded by regularity.
The remaining solution is $\delta a=\delta a_0e^{-s}$, corresponding to a variation of $a_0$ in Eq.~(\ref{eq:app_topological_orbit}).
This deformation is tangent to the invariant trajectory and can be absorbed into a translation of $s$.
It therefore changes the overall scale without generating a distinct trajectory in phase space.

In the scalar sector, the linearized equation for $\delta p$ takes the form
\begin{equation}
	\frac{d^2\delta p}{ds^2}
	+4\frac{d\delta p}{ds}
	-\left(m^2+q^2a_0^2e^{-2s}\right)\delta p=0.
	\label{eq:app_topological_scalar}
\end{equation}
Introducing the variable
\begin{equation}
	x=q\bar a=qa_0e^{-s},
	\label{eq:app_topological_x}
\end{equation}
and writing $\delta p=x^2f(x)$, we reduce Eq.~(\ref{eq:app_topological_scalar}) to the modified Bessel equation
\begin{equation}
	x^2\frac{d^2f}{dx^2}
	+x\frac{df}{dx}
	-(x^2+d_m^2)f=0,
	\qquad d_m=\sqrt{4+m^2}.
	\label{eq:app_topological_bessel_equation}
\end{equation}
The general solution is therefore
\begin{equation}
	\delta p=x^2
	\left[C_KK_{d_m}(x)+C_II_{d_m}(x)\right],
	\label{eq:app_topological_bessel}
\end{equation}
where $I_\nu$ and $K_\nu$ are the modified Bessel functions of the first and second kinds, respectively.

In the IR limit $x\to\infty$, the two independent solutions behave as
\begin{equation}
	\begin{aligned}
		x^2K_{d_m}(x)
		&\sim\sqrt{\frac{\pi}{2}}x^{3/2}e^{-x},\\
		x^2I_{d_m}(x)
		&\sim\frac{1}{\sqrt{2\pi}}x^{3/2}e^x.
	\end{aligned}
	\label{eq:app_topological_scalar_asymptotics}
\end{equation}
IR regularity requires $C_I=0$, leaving one independent regular scalar deformation.
Unlike the power-law irrelevant deformations around finite fixed points, this deformation decays exponentially in the inverse radial energy scale.
The corresponding corrections to the axial gauge field and the metric arise at quadratic order in the scalar deformation.

The regular IR data thus consist of the overall scale and the amplitude of the regular scalar deformation.
The latter defines the following dimensionless shooting parameter,
\begin{equation}
	c_{\mathrm{top}}
	=\lim_{a\to\infty}
	\frac{p}{(qa)^2K_{d_m}(qa)}
	=C_K,
	\label{eq:app_topological_shooting}
\end{equation}
where $C_K$ is defined using the dimensionless variable $x$ in Eq.~(\ref{eq:app_topological_bessel}).
For $m^2=-3$, the Bessel order is $d_m=1$, and the leading exponential reproduces the topological IR asymptotics of~\cite{Landsteiner2016}.

\subsection{Trivial AdS fixed point}
\label{app:trivial_ads}

The trivial AdS solution corresponds to the finite fixed point
\begin{equation}
	X_{\mathrm{triv}}=(0,0,p_0,0),
	\qquad
	p_0=\sqrt{-\frac{m^2}{\lambda}},
	\label{eq:app_trivial_fixed_point}
\end{equation}
at which
\begin{equation}
	B'=C'=H_0,
	\qquad
	H_0^2=1+\frac{(m^2)^2}{24\lambda}.
	\label{eq:app_trivial_H0}
\end{equation}
The first derivatives of $B'(X)$ and $C'(X)$ with respect to the phase-space variables vanish at this fixed point.
Using Eq.~(\ref{eq:app_fixed_point_J}), we obtain
\begin{equation}
	J_{\mathrm{triv}}=
	\begin{pmatrix}
		-1&H_0^{-1}&0&0\\
		2q^2p_0^2/H_0&-3&0&0\\
		0&0&0&H_0^{-1}\\
		0&0&-2m^2/H_0&-4
	\end{pmatrix}.
	\label{eq:app_trivial_J}
\end{equation}
As in the topological case, the axial and scalar sectors decouple at linear order.
The corresponding eigenvalues are
\begin{equation}
	\begin{aligned}
		\nu_{a,\pm}
		&=-2\pm\sqrt{1+\frac{2q^2p_0^2}{H_0^2}},\\
		\nu_{p,\pm}
		&=-2\pm\sqrt{4-\frac{2m^2}{H_0^2}}.
	\end{aligned}
	\label{eq:app_trivial_spectrum}
\end{equation}
All four eigenvalues are real.
For $m^2<0$, the scalar sector always contains one irrelevant and one relevant mode, with $\nu_{p,+}>0$ and $\nu_{p,-}<0$.
In the axial sector, $\nu_{a,-}$ is always negative, whereas the sign of $\nu_{a,+}$ depends on the bulk couplings.
An irrelevant axial deformation exists if and only if
\begin{equation}
	2q^2p_0^2>3H_0^2.
	\label{eq:app_trivial_axial_condition}
\end{equation}
In terms of the dimensionless combinations $\mu=-m^2/q^2$ and $\ell=\lambda/q^4$, this condition becomes
\begin{equation}
	\ell<\ell_1=\frac{\mu(16-\mu)}{24},
	\label{eq:app_ell1}
\end{equation}
which reduces to $\lambda<2q^2-3/8$ for $m^2=-3$.

When both irrelevant modes exist, their eigenvectors can be chosen as
\begin{equation}
	\begin{aligned}
		\mathbf e_a
		&=\left(1,H_0(1+\nu_{a,+}),0,0\right)^{\mathrm T},\\
		\mathbf e_p
		&=\left(0,0,1,H_0\nu_{p,+}\right)^{\mathrm T}.
	\end{aligned}
	\label{eq:app_trivial_eigenvectors}
\end{equation}
The regular IR expansion is then characterized by two independent amplitudes, $C_a$ and $C_p$,
\begin{equation}
		X(s)=X_{\mathrm{triv}}+C_a\mathbf e_a e^{\nu_{a,+}s}+C_p\mathbf e_p e^{\nu_{p,+}s}+\cdots,
	\label{eq:app_trivial_irrelevant_modes}
\end{equation}
where the ellipsis denotes nonlinear corrections determined by the IR amplitudes.
In particular, the axial deformation induces a scalar correction at order $e^{2\nu_{a,+}s}$, which may precede the homogeneous scalar mode in the IR expansion.
The coefficient $C_p$ therefore denotes the amplitude of the independent homogeneous scalar deformation, rather than the coefficient of the leading scalar correction.
Resonances among the exponents are treated by including the appropriate logarithmic terms.

Since the autonomous system is invariant under translations of $s$, the transformation $X(s)\to X(s+s_0)$ induces
\begin{equation}
	\begin{aligned}
		C_a&\longrightarrow C_ae^{\nu_{a,+}s_0},\\
		C_p&\longrightarrow C_pe^{\nu_{p,+}s_0},
	\end{aligned}
	\label{eq:app_trivial_amplitude_rescaling}
\end{equation}
in the absence of resonant mixing of the amplitudes.
Consequently, for $C_a>0$, the combination
\begin{equation}
	c_{\mathrm{triv}}
	=-\frac{C_p}{C_a^{\nu_{p,+}/\nu_{a,+}}}
	\label{eq:app_trivial_shooting}
\end{equation}
is invariant under radial translations and defines a dimensionless shooting parameter for the trivial solution family.
Equivalently, one may fix $C_a=1$ and use $c_{\mathrm{triv}}=-C_p$.
The latter prescription also provides a definition in resonant cases, with the logarithmic terms included in the IR expansion.

When $\ell>\ell_1$, both axial eigenvalues are negative, and only the scalar irrelevant mode remains.
Since $a=v_a=0$ defines an invariant subspace of the autonomous system, the local regular manifold of the trivial fixed point is confined to this subspace.
The usual trivial solution family with a nonzero UV axial source is therefore absent in this parameter regime.
At $\ell=\ell_1$, the axial eigenvalue $\nu_{a,+}$ vanishes, and the existence of regular axial deformations must be determined from the nonlinear evolution near the fixed point.

\section{Holographic renormalization}\label{app:renormalization}

In this appendix, we describe the holographic renormalization scheme and derive the thermodynamic relations used to compare competing solutions at identical boundary sources.
We work with $m^2=-3$ and $2\kappa_5^2=L=1$, with both boundary sources $M$ and $b$ having mass dimension one.

\subsection{On-shell action and counterterms}

Introducing a UV cutoff at $r=r_\Lambda$, the renormalized Lorentzian action is given by
\begin{equation}
	S_{L,\mathrm{ren}}
	=\lim_{r_\Lambda\to\infty}
	\left(S_{\mathrm{bulk}}+S_{\mathrm{GH}}+S_{\mathrm{ct}}\right).
	\label{eq:ren_action}
\end{equation}
For the homogeneous zero-temperature ansatz, the bulk action can be expressed in terms of the radial phase-space variables as
\begin{equation}
	\begin{aligned}
		S_{\mathrm{bulk}}
		=\int d^4x\,d\rho\,e^{3B+C}\Big[
		&-6H'-2K'-12H^2-6HK-2K^2+12\\
		&-\frac12v_a^2-v_p^2-q^2a^2p^2-\mathcal V(p)
		\Big],
	\end{aligned}
	\label{eq:ren_bulk_action}
\end{equation}
where $H=B'$, $K=C'$, and $\mathcal V(p)=-3p^2+\lambda p^4/2$, with primes denoting derivatives with respect to $\rho$.
The Chern--Simons term vanishes on the homogeneous background.
Using the equations of motion, the bulk Lagrangian $\mathcal L_{\mathrm{bulk}}$, given by the expression in square brackets above, reduces on shell to a total derivative,
\begin{equation}
	e^{3B+C}\mathcal L_{\mathrm{bulk}}
	=-2\frac{d}{d\rho}\left(e^{3B+C}H\right).
	\label{eq:ren_bulk_total_derivative}
\end{equation}
Since the IR boundary contribution vanishes for the zero-temperature solutions considered here, the on-shell bulk action becomes
\begin{equation}
	S_{\mathrm{bulk}}^{\mathrm{on\text{-}shell}}
	=-2\int_{r=r_\Lambda}d^4x\,e^{3B+C}H.
	\label{eq:ren_bulk_onshell}
\end{equation}
The Gibbons--Hawking term is given by
\begin{equation}
		S_{\mathrm{GH}}=2\int_{r=r_\Lambda}d^4x\sqrt{-\gamma}\,\nabla_\mu n^\mu=2\int_{r=r_\Lambda}d^4x\,e^{3B+C}(3H+K),
	\label{eq:ren_GH}
\end{equation}
where $\gamma_{ij}$ is the induced metric and $n^\mu$ is the outward-pointing unit normal vector.
Following~\cite{Landsteiner2016}, the counterterms relevant to a flat boundary metric are
\begin{equation}
	\begin{aligned}
		S_{\mathrm{ct}}
		=\int_{r=r_\Lambda}d^4x\sqrt{-\gamma}
		\Bigg\{&-6-|\Phi|^2
		+\log\frac{r_\Lambda}{\mu_{\mathrm{ren}}}
		\bigg[
		\frac14F_{ij}F^{ij}
		+\frac14F^5_{ij}F_5^{ij}+(D_i\Phi)^*D^i\Phi
		+h_c|\Phi|^4
		\bigg]\Bigg\},
	\end{aligned}
	\label{eq:ren_counterterms}
\end{equation}
where $\mu_{\mathrm{ren}}$ is the renormalization scale and $h_c=1/3+\lambda/2$.
For the homogeneous background, both induced field strengths vanish.
In terms of the phase-space variables, the counterterm action reduces to
\begin{equation}
	S_{\mathrm{ct}}
	=\int_{r=r_\Lambda}d^4x\,e^{3B+C}
	\left[
	-6-p^2
	+\log\frac{r_\Lambda}{\mu_{\mathrm{ren}}}
	\left(q^2a^2p^2+h_cp^4\right)
	\right].
	\label{eq:ren_reduction_ct}
\end{equation}
The coefficient of the logarithmic counterterm determines the scale anomaly,
\begin{equation}
	\begin{aligned}
		U(M,b)
		&=\lim_{r\to\infty}e^{3B+C}
		\left(q^2a^2p^2+h_cp^4\right)\\
		&=q^2M^2b^2+h_cM^4.
	\end{aligned}
	\label{eq:ren_anomaly_poly}
\end{equation}

Combining the on-shell bulk action, the Gibbons--Hawking term, and the counterterms, we obtain
\begin{equation}
	\begin{aligned}
		S_{L,\mathrm{ren}}^{\mathrm{on\text{-}shell}}
		=\lim_{r_\Lambda\to\infty}
		\int_{r=r_\Lambda}d^4x\,e^{3B+C}
		\Bigg[
		4H+2K-6-p^2+\log\frac{r_\Lambda}{\mu_{\mathrm{ren}}}
		\left(q^2a^2p^2+h_cp^4\right)
		\Bigg].
	\end{aligned}
	\label{eq:ren_onshell_action}
\end{equation}
Throughout this work, we adopt the same renormalization scheme for all competing solutions, without introducing additional finite counterterms.

\subsection{Renormalized energy density and one-point functions}

To evaluate the renormalized observables, we return to the original radial coordinate $r$, in which the UV expansions of the zero-temperature solutions take the form
\begin{equation}
	\begin{aligned}
		u(r)
		&=r^2-\frac{M^2}{3}
		+\frac{1}{r^2}
		\left(
		u_4+\frac{h_cM^4}{3}\log\frac{r}{\mu_{\mathrm{ren}}}
		\right)+\cdots,\\
		h(r)
		&=r^2-\frac{M^2}{3}
		+\frac{1}{r^2}
		\left[
		h_4+\left(\frac{h_cM^4}{3}+\frac12q^2b^2M^2\right)
		\log\frac{r}{\mu_{\mathrm{ren}}}
		\right]+\cdots,\\
		A_z(r)
		&=b+\frac{1}{r^2}
		\left(
		a_2-q^2bM^2\log\frac{r}{\mu_{\mathrm{ren}}}
		\right)+\cdots,\\
		\phi(r)
		&=\frac{M}{r}+\frac{1}{r^3}
		\left[
		\phi_3-\left(h_cM^3+\frac12q^2b^2M\right)
		\log\frac{r}{\mu_{\mathrm{ren}}}
		\right]+\cdots,
	\end{aligned}
	\label{eq:ren_uv_expansions}
\end{equation}
where $u_4$, $h_4$, $a_2$, and $\phi_3$ are the normalizable UV coefficients.
Substituting these expansions into the radial constraints~\eqref{eq:rg_metric_constraint} and \eqref{eq:rg_hamiltonian}, we obtain
\begin{equation}
	h_4=u_4-\frac12 b a_2-\frac18q^2b^2M^2,
	\label{eq:ren_metric_constraint}
\end{equation}
and
\begin{equation}
	-12u_4+2ba_2-4M\phi_3
	+q^2b^2M^2+\left(\frac79+\frac{\lambda}{2}\right)M^4=0.
	\label{eq:ren_uv_constraint}
\end{equation}
Thus, at fixed boundary sources $(M,b)$, we may choose $\phi_3$ and $a_2$ as the two independent normalizable coefficients and eliminate $u_4$ and $h_4$ using the above constraints.

Substituting the UV expansions~\eqref{eq:ren_uv_expansions} into the renormalized on-shell action~\eqref{eq:ren_onshell_action} and eliminating the normalizable metric coefficients, we obtain the energy density
\begin{equation}
	\begin{aligned}
		\varepsilon
		=-\frac{S_{L,\mathrm{ren}}^{\mathrm{on\text{-}shell}}}{V_4}
        =-M\phi_3-\frac12ba_2
		-\frac14q^2b^2M^2-\frac{\lambda}{8}M^4,
	\end{aligned}
	\label{eq:ren_energy_uv}
\end{equation}
where $V_4$ is the boundary spacetime volume.

The renormalized scalar and axial responses, denoted by $O$ and $J$, are defined through the variation of the renormalized on-shell action at fixed boundary metric and renormalization scale,
\begin{equation}
	\frac{\delta S_{L,\mathrm{ren}}^{\mathrm{on\text{-}shell}}}{V_4}
	=O\,\delta M+J\,\delta b.
	\label{eq:ren_variation_def}
\end{equation}
To evaluate these responses, we first vary the full regulated action before removing the UV cutoff.
Upon imposing the equations of motion, the bulk variations reduce to radial canonical momenta, whose divergences are canceled by the variations of the counterterms.
At fixed boundary metric, the resulting variation is
\begin{equation}
	\begin{aligned}
		\delta S_{L,\mathrm{ren}}^{\mathrm{on\text{-}shell}}
		=\lim_{r_\Lambda\to\infty}\int_{r=r_\Lambda}d^4x
		\Big\{&
		e^{3B+C}\left[
		-2(v_p+p)
		+\ell_r(2q^2a^2p+4h_cp^3)
		\right]\delta p\\
		&+e^{3B}\left[
		-v_a+2q^2ap^2\ell_r
		\right]\delta A_z
		\Big\},
	\end{aligned}
	\label{eq:ren_onshell_variation}
\end{equation}
where $\ell_r=\log(r_\Lambda/\mu_{\mathrm{ren}})$.
Substituting the UV expansions~\eqref{eq:ren_uv_expansions} and using $\delta p=\delta M/r+\cdots$ and $\delta A_z=\delta b+\cdots$, we obtain
\begin{equation}
	\begin{aligned}
		O
		&=4\phi_3+q^2b^2M
		+\left(\frac13+\lambda\right)M^3,\\
		J
		&=2a_2+q^2bM^2.
	\end{aligned}
	\label{eq:ren_responses_uv}
\end{equation}
Alternatively, one may first remove the UV cutoff and then vary the finite on-shell action.
In this case, the implicit dependence of the normalizable coefficients $\phi_3$ and $a_2$ on the boundary sources must be taken into account, since these coefficients are determined by the full bulk solution subject to the IR boundary conditions.
Both procedures yield the same renormalized responses when the variation is performed along a family of regular on-shell solutions.

\subsection{Ward identity and thermodynamic relations}

For a differentiable family of regular zero-temperature solutions, the on-shell variation~\eqref{eq:ren_variation_def} implies the thermodynamic relation
\begin{equation}
	d\varepsilon=-O\,dM-J\,db,
	\label{eq:ren_first_law}
\end{equation}
at fixed renormalization scale.

The logarithmic counterterm introduces an anomalous dependence of the energy density on the renormalization scale,
\begin{equation}
	\mu_{\mathrm{ren}}
	\frac{\partial\varepsilon}{\partial\mu_{\mathrm{ren}}}
	=U(M,b).
	\label{eq:ren_scale_variations}
\end{equation}
Dimensional covariance under a simultaneous rescaling of $M$, $b$, and $\mu_{\mathrm{ren}}$, together with Eq.~\eqref{eq:ren_first_law}, yields the scale Ward identity
\begin{equation}
	4\varepsilon
	=U-MO-bJ.
	\label{eq:ren_ward_dimensional}
\end{equation}
This identity can also be verified directly from the UV expressions for the energy density and the renormalized responses in Eqs.~\eqref{eq:ren_energy_uv} and \eqref{eq:ren_responses_uv}.

We introduce the dimensionless quantities
\begin{equation}
	\mathcal E=\frac{\varepsilon}{b^4},
	\qquad
	\mathcal O=\frac{O}{b^3},
	\qquad
	\mathcal J=\frac{J}{b^3},
	\qquad
	g=\frac{M}{b},
	\label{eq:ren_normalized_quantities}
\end{equation}
and evaluate the renormalized observables at $\mu_{\mathrm{ren}}=b$.
The thermodynamic relation~\eqref{eq:ren_first_law} at fixed $b$ and the scale Ward identity~\eqref{eq:ren_ward_dimensional} then become
\begin{equation}
	\frac{d\mathcal E_i}{dg}=-\mathcal O_i,
	\label{eq:ren_branch_slope}
\end{equation}
and
\begin{equation}
	\mathcal E_i
	=\frac14\left(
	q^2g^2+h_cg^4-g\mathcal O_i-\mathcal J_i
	\right),
	\label{eq:ren_energy_ward}
\end{equation}
respectively, where $i$ labels a solution branch.
Combining these two relations gives
\begin{equation}
	g\frac{d\mathcal O_i}{dg}
	+\frac{d\mathcal J_i}{dg}
	=2q^2g+4h_cg^3+3\mathcal O_i,
	\label{eq:ren_response_derivative_identity}
\end{equation}
which provides a differential consistency condition for the renormalized responses along each branch.

Although the individual renormalized observables are scheme dependent, changes in the renormalization scale and finite local counterterms introduce only local, source-dependent contributions.
These contributions cancel in differences between competing solutions at identical boundary sources.
Defining $\Delta X=X_{\mathrm{triv}}-X_{\mathrm{topo}}$ for $X=\mathcal E,\mathcal O,\mathcal J$, we obtain
\begin{equation}
	\Delta\mathcal E
	=-\frac14\left(g\Delta\mathcal O+\Delta\mathcal J\right),
	\qquad
	\frac{d\Delta\mathcal E}{dg}=-\Delta\mathcal O.
	\label{eq:ren_branch_difference}
\end{equation}
Both the energy difference and the discontinuities in the conjugate responses are therefore independent of the renormalization scheme.

To resolve weak first-order transitions numerically, we evaluate the energy difference directly from the regulated on-shell action at matched boundary sources and a common physical UV cutoff before extrapolating to the AdS boundary.
The Ward identity~\eqref{eq:ren_energy_ward} and the thermodynamic relation~\eqref{eq:ren_branch_difference} provide independent checks of numerical consistency.

At finite temperature, the relevant thermodynamic potential is the free-energy density $\Omega=\varepsilon-Ts_{\mathrm{ent}}$, where $s_{\mathrm{ent}}$ is the entropy density.
The thermodynamic relation and the scale Ward identity generalize to
\begin{equation}
	\begin{aligned}
		d\Omega
		&=-s_{\mathrm{ent}}\,dT-O\,dM-J\,db,\\
		4\Omega
		&=U-MO-bJ-Ts_{\mathrm{ent}},
	\end{aligned}
	\label{eq:ren_finiteT_extension}
\end{equation}
which reduce to their zero-temperature counterparts as $T\to0$ for the solutions considered here.

\section[Finite-temperature RG equations and horizon regularity]{ {Finite-temperature RG equations and horizon regularity}}
\label{app:thermal-rg}

\subsection[Metric derivatives and the thermal perturbation]{ {Metric derivatives and the thermal perturbation}}
\label{app:thermal-rg:equations}

\noindent  {Substituting the metric relations~\eqref{eq:finiteT_warp_relations} into the Hamiltonian constraint~\eqref{eq:finiteT_hamiltonian} gives
\begin{equation}
    12(B')^2+(6w-3av_a)B'-wav_a
    =12+v_p^2+\frac{v_a^2}{2}-V_s-q^2a^2p^2.
    \label{eq:thermal_rg_quadratic}
\end{equation}
Since $S=4B'+w-av_a/2$, completing the square yields
\begin{equation}
    \begin{aligned}
        \frac{S^2}{16}&=\mathcal D_T
        \equiv\mathcal D_0+\frac{w^2}{16}+\frac{wav_a}{48},\\
        \mathcal D_0&=1+\frac{a^2v_a^2}{64}
        +\frac{1}{12}\left(v_p^2+\frac{v_a^2}{2}-V_s-q^2a^2p^2\right).
    \end{aligned}
    \label{eq:thermal_rg_discriminant}
\end{equation}
The branch with $S\to4$ in the UV gives
\begin{equation}
    S=4\sqrt{\mathcal D_T},\qquad
    B'=\sqrt{\mathcal D_T}+\frac{av_a}{8}-\frac{w}{4}.
    \label{eq:thermal_rg_metric_derivatives}
\end{equation}
Together with Eq.~\eqref{eq:finiteT_warp_relations}, these expressions close the system~\eqref{eq:finiteT_eom}.%
\footnote{For related formulations of finite-temperature RG flows in Einstein--scalar theories, see~\cite{Gursoy2009,Golubtsova2024}.}}

 {To evaluate the last column of $J_T$, we differentiate at fixed $X=(a,v_a,p,v_p)$.
Using $a_*v_{a*}=2(1-\beta)B'_*$ and $S_*=(3+\beta)B'_*$ at the Lifshitz fixed point, we find
\begin{equation}
    \left.\partial_w B'\right|_*
    =\left.\partial_w C'\right|_*
    =\frac{a_*v_{a*}}{24S_*}-\frac14
    =-\frac{\beta+2}{3(3+\beta)}.
    \label{eq:thermal_rg_w_derivative}
\end{equation}
Since $X'_*=0$, differentiating $dX/ds=X'/B'$ gives
\begin{equation}
    \boldsymbol{j}^{\mathsf T}
    =\left.\partial_w\!\left(\frac{dX}{ds}\right)\right|_*
    =\frac{1}{B'_*}
    \left.\begin{pmatrix}
        -a\,\partial_w C' & -v_a(1+3\partial_w B') & 0 & 0
    \end{pmatrix}^{\mathsf T}\right|_*,
    \label{eq:thermal_rg_jacobian_column}
\end{equation}
in agreement with Eq.~\eqref{eq:finiteT_jacobian}.}

\subsection[Horizon fixed points and critical trajectories]{ {Horizon fixed points and critical trajectories}}
\label{app:thermal-rg:horizon}

\noindent  {We use the radial parameter $\xi$ defined in Eq.~\eqref{eq:finiteT_flow_parameter} and denote derivatives with respect to $\xi$ by dots.
Writing $\zeta=1-y_T=1/(1+w)$ and $\widehat S=\zeta S$, we obtain
\begin{equation}
    \begin{aligned}
        \widehat S&=\sqrt{y_T^2+\frac{\zeta y_Tav_a}{3}+16\zeta^2\mathcal D_0},\\
        \dot B&=\frac{\widehat S-y_T}{4}+\frac{\zeta av_a}{8},
        \qquad \dot C=\dot B-\frac{\zeta av_a}{2}.
    \end{aligned}
    \label{eq:thermal_rg_compact_metric}
\end{equation}
The evolution equations~\eqref{eq:finiteT_eom} then take the regular form
\begin{equation}
    \begin{aligned}
        \dot a&=\zeta v_a-\dot C a,
        &\dot v_a&=2q^2ap^2\zeta-(3\dot B+y_T)v_a,\\
        \dot p&=\zeta v_p,
        &\dot v_p&=\zeta\mathcal P-\widehat S v_p,\\
        \dot\zeta&=\zeta y_T\widehat S,
        &\mathcal P&\equiv p(m^2+q^2a^2+\lambda p^2).
    \end{aligned}
    \label{eq:thermal_rg_compact_system}
\end{equation}
At $\zeta=0$, we have $\widehat S=1$ and $\dot B=\dot C=0$, so the fixed-point conditions reduce to $v_a=v_p=0$.
The horizon fixed points thus form the two-dimensional subspace
\begin{equation}
    \mathcal H=\bigl\{(a,v_a,p,v_p,\zeta)\mid v_a=v_p=\zeta=0\bigr\},
    \label{eq:thermal_rg_horizon_manifold}
\end{equation}
parametrized by the horizon data $(a_H,p_H)$ in Eq.~\eqref{eq:finiteT_horizon_data}.}

 {At any point of $\mathcal H$, the first variations of $\dot B$ and $\dot C$ vanish.
The linearized equations are thus
\begin{equation}
    \begin{aligned}
        \delta\dot a&=\delta\dot p=0,\qquad
        \delta\dot\zeta=\delta\zeta,\\
        \delta\dot v_a&=-\delta v_a+2q^2a_Hp_H^2\,\delta\zeta,\\
        \delta\dot v_p&=-\delta v_p+\mathcal P_H\,\delta\zeta,
    \end{aligned}
    \label{eq:thermal_rg_horizon_linear}
\end{equation}
where $\mathcal P_H=\mathcal P(a_H,p_H)$.
The two zero modes vary the horizon data, while the two modes proportional to $e^{-\xi}$ diverge as $\xi\to-\infty$ and are excluded by regularity.
For fixed $(a_H,p_H)$, the sole remaining mode has eigenvalue $+1$ and eigenvector
\begin{equation}
    \mathbf e_+=\left(0,\,q^2a_Hp_H^2,\,0,\,\frac{\mathcal P_H}{2},\,1\right)^{\mathsf T}.
    \label{eq:thermal_rg_horizon_outgoing}
\end{equation}
The exterior corresponds to $\zeta\sim A e^\xi$ with $A>0$.
Changing $A$ merely shifts the origin of $\xi$, so each point of $\mathcal H$ determines a unique regular outgoing trajectory.}

The union of these trajectories forms the three-dimensional unstable manifold of $\mathcal H$ on the exterior side.
At the Lifshitz fixed point, $ds/d\xi=\zeta B'\to B'_*>0$, so the change of radial parameter preserves the number of decaying modes.
In region IV, Eq.~\eqref{eq:finiteT_Lifshitz_spectrum} therefore gives a four-dimensional stable manifold for the outward flow.
If the two manifolds intersect transversely, their intersection has dimension $2$.
One dimension parametrizes motion along each trajectory, leaving a one-parameter family of trajectories connecting the horizon to the Lifshitz fixed point.
Their horizon data trace out a critical curve in the $(a_H,p_H)$ plane, which is depicted as the purple curve in Fig.~\ref{fig:finiteT_RG_flow}.

\bibliography{reference}

@article{BelitzKirkpatrickVojta1999,
  author  = {Belitz, D. and Kirkpatrick, T. R. and Vojta, T.},
  title   = {First Order Transitions and Multicritical Points in Weak Itinerant Ferromagnets},
  journal = {Phys. Rev. Lett.},
  volume  = {82},
  pages   = {4707--4710},
  year    = {1999},
  doi     = {10.1103/PhysRevLett.82.4707}
}

@book{Zaanen2015,
  author = {Zaanen, Jan and Sun, Ya-Wen and Liu, Yan and Schalm, Koenraad},
  title = {Holographic Duality in Condensed Matter Physics},
  year = {2015},
  doi = {10.1017/CBO9781139942492},
  publisher = {Cambridge University Press},
  address = {Cambridge},
  isbn = {9781107080089}
}

@book{HartnollLucasSachdev2018,
  author = {Hartnoll, Sean A. and Lucas, Andrew and Sachdev, Subir},
  title = {Holographic Quantum Matter},
  year = {2018},
  eprint = {1612.07324},
  archivePrefix = {arXiv},
  publisher = {MIT Press},
  address = {Cambridge, MA},
  isbn = {9780262038430}
}

@article{LandsteinerLiuSun2020,
  author = {Landsteiner, Karl and Liu, Yan and Sun, Ya-Wen},
  title = {Holographic topological semimetals},
  journal = {Sci. China Phys. Mech. Astron.},
  volume = {63},
  pages = {250001},
  year = {2020},
  doi = {10.1007/s11433-019-1477-7},
  eprint = {1911.07978},
  archivePrefix = {arXiv}
}

@article{Chen:2026rew,
    author = "Chen, Xiantong and Ji, Xuanting and Ju, Xin-Xiang and Li, Wen-Peng and Sun, Ya-Wen",
    title = "{Long-range multipartite entanglement in holographic gapless systems}",
    eprint = "2608.09056",
    archivePrefix = "arXiv",
    primaryClass = "hep-th",
    doi = "10.1007/JHEP12(2026)044",
    journal = "JHEP",
    volume = "12",
    pages = "044",
    year = "2026"
}

@article{Chen:2026flr,
    author = "Chen, Xiantong and Ji, Xuanting and Li, Wen-Peng and Sun, Ya-Wen and Wang, Yuandong",
    title = "{Universality and anisotropy of long-distance holographic entanglement in the holographic Weyl--$Z_2$ semimetal}",
    eprint = "2612.30275",
    archivePrefix = "arXiv",
    primaryClass = "hep-th",
    month = "12",
    year = "2026"
}

@article{Wan2011,
  author = {Wan, Xiangang and Turner, Ari M. and Vishwanath, Ashvin and Savrasov, Sergey Y.},
  title = {Topological semimetal and {Fermi}-arc surface states in the electronic structure of pyrochlore iridates},
  journal = {Phys. Rev. B},
  volume = {83},
  pages = {205101},
  year = {2011},
  doi = {10.1103/PhysRevB.83.205101}
}

@article{BurkovBalents2011,
  author = {Burkov, A. A. and Balents, Leon},
  title = {{Weyl} Semimetal in a Topological Insulator Multilayer},
  journal = {Phys. Rev. Lett.},
  volume = {107},
  pages = {127205},
  year = {2011},
  doi = {10.1103/PhysRevLett.107.127205}
}

@article{Yang2011,
  author = {Yang, Kai-Yu and Lu, Yuan-Ming and Ran, Ying},
  title = {Quantum {Hall} effects in a {Weyl} semimetal: Possible application in pyrochlore iridates},
  journal = {Phys. Rev. B},
  volume = {84},
  pages = {075129},
  year = {2011},
  doi = {10.1103/PhysRevB.84.075129}
}

@article{Xu2015,
  author = {Xu, Su-Yang and Belopolski, Ilya and Alidoust, Nasser and Neupane, Madhab and Bian, Guang and Zhang, Chenglong and Sankar, Raman and Chang, Guoqing and Yuan, Zhujun and Lee, Chi-Cheng and Huang, Shin-Ming and Zheng, Hao and Ma, Jie and Sanchez, Daniel S. and Wang, Bao Kai and Bansil, Arun and Chou, Fangcheng and Shibayev, Pavel P. and Lin, Hsin and Jia, Shuang and Hasan, M. Zahid},
  title = {Discovery of a {Weyl} fermion semimetal and topological {Fermi} arcs},
  journal = {Science},
  volume = {349},
  pages = {613--617},
  year = {2015},
  doi = {10.1126/science.aaa9297}
}

@article{Lv2015,
  author = {Lv, B. Q. and Weng, H. M. and Fu, B. B. and Wang, X. P. and Miao, H. and Ma, J. and Richard, P. and Huang, X. C. and Zhao, L. X. and Chen, G. F. and Fang, Z. and Dai, X. and Qian, T. and Ding, H.},
  title = {Experimental Discovery of {Weyl} Semimetal {TaAs}},
  journal = {Phys. Rev. X},
  volume = {5},
  pages = {031013},
  year = {2015},
  doi = {10.1103/PhysRevX.5.031013}
}

@article{Lai2018,
  author = {Lai, Hsin-Hua and Grefe, Sarah E. and Paschen, Silke and Si, Qimiao},
  title = {{Weyl--Kondo} semimetal in heavy-fermion systems},
  journal = {Proc. Natl. Acad. Sci. U.S.A.},
  volume = {115},
  pages = {93--97},
  year = {2018},
  doi = {10.1073/pnas.1715851115}
}

@article{Dzsaber2017,
  author = {Dzsaber, S. and Prochaska, L. and Sidorenko, A. and Eguchi, G. and Svagera, R. and Waas, M. and Prokofiev, A. and Si, Q. and Paschen, S.},
  title = {{Kondo} Insulator to Semimetal Transformation Tuned by Spin-Orbit Coupling},
  journal = {Phys. Rev. Lett.},
  volume = {118},
  pages = {246601},
  year = {2017},
  doi = {10.1103/PhysRevLett.118.246601}
}

@article{Roy2017,
  author = {Roy, Bitan and Goswami, Pallab and Juri\v{c}i\'{c}, Vladimir},
  title = {Interacting {Weyl} fermions: Phases, phase transitions, and global phase diagram},
  journal = {Phys. Rev. B},
  volume = {95},
  pages = {201102},
  year = {2017},
  doi = {10.1103/PhysRevB.95.201102},
  eprint = {1610.05762},
  archivePrefix = {arXiv},
  primaryClass = {cond-mat.str-el}
}

@article{Crippa2020,
  author = {Crippa, L. and Amaricci, A. and Wagner, N. and Sangiovanni, G. and Budich, J. C. and Capone, M.},
  title = {Nonlocal annihilation of {Weyl} fermions in correlated systems},
  journal = {Phys. Rev. Research},
  volume = {2},
  pages = {012023},
  year = {2020},
  doi = {10.1103/PhysRevResearch.2.012023}
}

@article{LandsteinerLiu2016,
  author = {Landsteiner, Karl and Liu, Yan},
  title = {The holographic {Weyl} semi-metal},
  journal = {Phys. Lett. B},
  volume = {753},
  pages = {453--457},
  year = {2016},
  doi = {10.1016/j.physletb.2015.12.052},
  eprint = {1505.04772},
  archivePrefix = {arXiv},
  primaryClass = {hep-th}
}

@article{Landsteiner2016,
  author = {Landsteiner, Karl and Liu, Yan and Sun, Ya-Wen},
  title = {Quantum phase transition between a topological and a trivial semimetal from holography},
  journal = {Phys. Rev. Lett.},
  volume = {116},
  pages = {081602},
  year = {2016},
  doi = {10.1103/PhysRevLett.116.081602},
  eprint = {1511.05505},
  archivePrefix = {arXiv},
  primaryClass = {hep-th}
}

@article{Copetti2017,
  author = {Copetti, Christian and Fern\'{a}ndez-Pend\'{a}s, Jorge and Landsteiner, Karl},
  title = {Axial {Hall} effect and universality of holographic {Weyl} semi-metals},
  journal = {J. High Energy Phys.},
  volume = {02},
  pages = {138},
  year = {2017},
  doi = {10.1007/JHEP02(2017)138},
  eprint = {1611.08125},
  archivePrefix = {arXiv},
  primaryClass = {hep-th}
}

@article{Landsteiner2015Magneto,
  author = {Landsteiner, Karl and Liu, Yan and Sun, Ya-Wen},
  title = {Negative magnetoresistivity in chiral fluids and holography},
  journal = {J. High Energy Phys.},
  volume = {03},
  pages = {127},
  year = {2015},
  doi = {10.1007/JHEP03(2015)127},
  eprint = {1410.6399},
  archivePrefix = {arXiv}
}

@article{JimenezAlba2015,
  author = {Jim\'{e}nez-Alba, Amadeo and Landsteiner, Karl and Liu, Yan and Sun, Ya-Wen},
  title = {Anomalous magnetoconductivity and relaxation times in holography},
  journal = {J. High Energy Phys.},
  volume = {07},
  pages = {117},
  year = {2015},
  doi = {10.1007/JHEP07(2015)117},
  eprint = {1504.06566},
  archivePrefix = {arXiv}
}

@article{SunYang2016,
  author = {Sun, Ya-Wen and Yang, Qing},
  title = {Negative magnetoresistivity in holography},
  journal = {J. High Energy Phys.},
  volume = {09},
  pages = {122},
  year = {2016},
  doi = {10.1007/JHEP09(2016)122},
  eprint = {1603.02624},
  archivePrefix = {arXiv}
}

@article{Landsteiner2016Odd,
  author = {Landsteiner, Karl and Liu, Yan and Sun, Ya-Wen},
  title = {Odd viscosity in the quantum critical region of a holographic {Weyl} semimetal},
  journal = {Phys. Rev. Lett.},
  volume = {117},
  pages = {081604},
  year = {2016},
  doi = {10.1103/PhysRevLett.117.081604},
  eprint = {1604.01346},
  archivePrefix = {arXiv}
}

@article{JiLiuWu2019,
  author = {Ji, Xuanting and Liu, Yan and Wu, Xin-Meng},
  title = {Chiral vortical conductivity across a topological phase transition from holography},
  journal = {Phys. Rev. D},
  volume = {100},
  pages = {126013},
  year = {2019},
  doi = {10.1103/PhysRevD.100.126013},
  eprint = {1904.08058},
  archivePrefix = {arXiv}
}

@article{Ahn2024CMW,
  author = {Ahn, Yongjun and Baggioli, Matteo and Liu, Yan and Wu, Xin-Meng},
  title = {Chiral magnetic waves in strongly coupled {Weyl} semimetals},
  journal = {J. High Energy Phys.},
  volume = {03},
  pages = {124},
  year = {2024},
  doi = {10.1007/JHEP03(2024)124},
  eprint = {2401.07772},
  archivePrefix = {arXiv}
}

@article{LiuSun2018Nodal,
  author = {Liu, Yan and Sun, Ya-Wen},
  title = {Topological nodal line semimetals in holography},
  journal = {J. High Energy Phys.},
  volume = {12},
  pages = {072},
  year = {2018},
  doi = {10.1007/JHEP12(2018)072},
  eprint = {1801.09357},
  archivePrefix = {arXiv}
}

@article{LiuWu2021,
  author = {Liu, Yan and Wu, Xin-Meng},
  title = {An improved holographic nodal line semimetal},
  journal = {J. High Energy Phys.},
  volume = {05},
  pages = {141},
  year = {2021},
  doi = {10.1007/JHEP05(2021)141},
  eprint = {2012.12602},
  archivePrefix = {arXiv}
}

@article{Ji2021WeylZ2,
  author = {Ji, Xuanting and Liu, Yan and Sun, Ya-Wen and Zhang, Yun-Long},
  title = {A {Weyl-$Z_2$} semimetal from holography},
  journal = {J. High Energy Phys.},
  volume = {12},
  pages = {066},
  year = {2021},
  doi = {10.1007/JHEP12(2021)066},
  eprint = {2109.05993},
  archivePrefix = {arXiv}
}

@article{ChuJiSun2024,
  author = {Chu, Haoqi and Ji, Xuanting and Sun, Ya-Wen},
  title = {Coexistence of topological semimetal states in holography},
  journal = {J. High Energy Phys.},
  volume = {05},
  pages = {166},
  year = {2024},
  doi = {10.1007/JHEP05(2024)166},
  eprint = {2403.02669},
  archivePrefix = {arXiv}
}

@article{JiSun2024EFT,
  author = {Ji, Xuanting and Sun, Ya-Wen},
  title = {Topological phase transitions of semimetal states in effective field theory models},
  journal = {Eur. Phys. J. Plus},
  volume = {139},
  pages = {485},
  year = {2024},
  doi = {10.1140/epjp/s13360-024-05291-z},
  eprint = {2302.07421},
  archivePrefix = {arXiv}
}

@article{Juricic2020,
  author = {Juri\v{c}i\'{c}, Vladimir and Salazar Landea, Ignacio and Soto-Garrido, Rodrigo},
  title = {Phase transitions in a holographic multi-{Weyl} semimetal},
  journal = {J. High Energy Phys.},
  volume = {07},
  pages = {052},
  year = {2020},
  doi = {10.1007/JHEP07(2020)052},
  eprint = {2005.10387},
  archivePrefix = {arXiv}
}

@article{Kiczek2021Z2Dirac,
  author = {Kiczek, Bart\l{}omiej and Rogatko, Marek and Wysoki\'{n}ski, Karol I.},
  title = {Anomalous {Hall} conductivity of the holographic {$Z_2$} {Dirac} semimetals},
  journal = {Phys. Rev. D},
  volume = {104},
  pages = {086022},
  year = {2021},
  doi = {10.1103/PhysRevD.104.086022},
  eprint = {2010.13095},
  archivePrefix = {arXiv}
}

@article{Bahamondes2024,
  author = {Bahamondes, Sebasti\'{a}n and Salazar Landea, Ignacio and Soto-Garrido, Rodrigo},
  title = {Holographic description of an anisotropic {Dirac} semimetal},
  journal = {J. High Energy Phys.},
  volume = {09},
  pages = {080},
  year = {2024},
  doi = {10.1007/JHEP09(2024)080},
  eprint = {2406.00156},
  archivePrefix = {arXiv}
}

@article{LiuSun2018Invariants,
  author = {Liu, Yan and Sun, Ya-Wen},
  title = {Topological invariants for holographic semimetals},
  journal = {J. High Energy Phys.},
  volume = {10},
  pages = {189},
  year = {2018},
  doi = {10.1007/JHEP10(2018)189},
  eprint = {1809.00513},
  archivePrefix = {arXiv}
}

@article{ChenJiSun2025Z2,
  author = {Chen, Xiantong and Ji, Xuanting and Sun, Ya-Wen},
  title = {Topological invariant for holographic {Weyl-$Z_2$} semimetal},
  journal = {J. High Energy Phys.},
  volume = {08},
  pages = {048},
  year = {2025},
  doi = {10.1007/JHEP08(2025)048},
  eprint = {2503.12791},
  archivePrefix = {arXiv}
}

@article{ChenJiSun2025Coexist,
  author = {Chen, Xiantong and Ji, Xuanting and Sun, Ya-Wen},
  title = {Topological invariant for holographic {Weyl}-Nodal line coexisting semimetal},
  journal = {J. High Energy Phys.},
  volume = {11},
  pages = {162},
  year = {2025},
  doi = {10.1007/JHEP11(2025)162},
  eprint = {2509.15574},
  archivePrefix = {arXiv}
}

@article{Ammon2017Surface,
  author = {Heinrich, Markus and Jim\'{e}nez-Alba, Amadeo and Moeckel, Sebastian and Ammon, Martin},
  title = {Surface States in Holographic {Weyl} Semimetals},
  journal = {Phys. Rev. Lett.},
  volume = {118},
  pages = {201601},
  year = {2017},
  doi = {10.1103/PhysRevLett.118.201601},
  eprint = {1612.00836},
  archivePrefix = {arXiv}
}

@article{Rodgers2021Nodal,
  author = {Rodgers, Ronnie and Mauri, Enea and G\"{u}rsoy, Umut and Stoof, Henk T. C.},
  title = {Thermodynamics and transport of holographic nodal line semimetals},
  journal = {J. High Energy Phys.},
  volume = {11},
  pages = {191},
  year = {2021},
  doi = {10.1007/JHEP11(2021)191},
  eprint = {2109.07187},
  archivePrefix = {arXiv}
}

@article{BaggioliGiataganas2021,
  author = {Baggioli, Matteo and Giataganas, Dimitrios},
  title = {Detecting Topological Quantum Phase Transitions via the {c}-Function},
  journal = {Phys. Rev. D},
  volume = {103},
  pages = {026009},
  year = {2021},
  doi = {10.1103/PhysRevD.103.026009},
  eprint = {2007.07273},
  archivePrefix = {arXiv}
}

@article{BaggioliLiuWu2023,
  author = {Baggioli, Matteo and Liu, Yan and Wu, Xin-Meng},
  title = {Entanglement entropy as an order parameter for strongly coupled nodal line semimetals},
  journal = {J. High Energy Phys.},
  volume = {05},
  pages = {221},
  year = {2023},
  doi = {10.1007/JHEP05(2023)221},
  eprint = {2302.11096},
  archivePrefix = {arXiv}
}

@article{ChenJiSun2026Nodal,
  author = {Chen, Xiantong and Ji, Xuanting and Sun, Ya-Wen},
  title = {Multipartite entanglement characterizing topological phase transitions in holographic nodal line semimetals},
  journal = {J. High Energy Phys.},
  volume = {07},
  pages = {072},
  year = {2026},
  doi = {10.1007/JHEP07(2026)072},
  eprint = {2602.01545},
  archivePrefix = {arXiv}
}

@article{ChenEtAl2026Weyl,
    author = {Chen, Xiantong and Ji, Xuanting and Li, Wen-Peng and Sun, Ya-Wen},
    title = {Detecting Topological Transitions and Anisotropy through Multipartite Entanglement in Holographic {Weyl} Semimetals},
    year = {2026},
    eprint = {2606.05757},
    archivePrefix = {arXiv},
    primaryClass = {hep-th}
}

@article{GaoLiuLyu2023,
  author = {Gao, Ling-Long and Liu, Yan and Lyu, Hong-Da},
  title = {Black hole interiors in holographic topological semimetals},
  journal = {J. High Energy Phys.},
  volume = {03},
  pages = {034},
  year = {2023},
  doi = {10.1007/JHEP03(2023)034},
  eprint = {2301.01468},
  archivePrefix = {arXiv}
}

@article{LiuZhao2018,
  author = {Liu, Yan and Zhao, Junkun},
  title = {{Weyl} semimetal/insulator transition from holography},
  journal = {J. High Energy Phys.},
  volume = {12},
  pages = {124},
  year = {2018},
  doi = {10.1007/JHEP12(2018)124},
  eprint = {1809.08601},
  archivePrefix = {arXiv},
  primaryClass = {hep-th}
}

@article{Fadafan2021,
  author = {Bitaghsir Fadafan, Kazem and O'Bannon, Andy and Rodgers, Ronnie and Russell, Matthew},
  title = {A {Weyl} semimetal from {AdS/CFT} with flavour},
  journal = {J. High Energy Phys.},
  volume = {04},
  pages = {162},
  year = {2021},
  doi = {10.1007/JHEP04(2021)162},
  eprint = {2012.11434},
  archivePrefix = {arXiv},
  primaryClass = {hep-th}
}

@article{Iqbal2015,
  author = {Iqbal, Nabil and Liu, Hong and Mezei, M\'{a}rk},
  title = {Quantum phase transitions in semilocal quantum liquids},
  journal = {Phys. Rev. D},
  volume = {91},
  pages = {025024},
  year = {2015},
  doi = {10.1103/PhysRevD.91.025024},
  eprint = {1108.0425},
  archivePrefix = {arXiv},
  primaryClass = {hep-th}
}

@article{Mateos2007,
  author        = {Mateos, David and Myers, Robert C. and Thomson, Rowan M.},
  title         = {Thermodynamics of the Brane},
  journal       = {JHEP},
  volume        = {05},
  pages         = {067},
  year          = {2007},
  doi           = {10.1088/1126-6708/2007/05/067},
  eprint        = {hep-th/0701132},
  archivePrefix = {arXiv}
}

@article{Mateos2006,
    author        = {Mateos, David and Myers, Robert C.
                     and Thomson, Rowan M.},
    title         = {Holographic Phase Transitions
                     with Fundamental Matter},
    journal       = {Phys. Rev. Lett.},
    volume        = {97},
    pages         = {091601},
    year          = {2006},
    doi           = {10.1103/PhysRevLett.97.091601},
    eprint        = {hep-th/0605046},
    archivePrefix = {arXiv}
}

@article{FilevJohnson2008,
    author        = {Filev, Veselin G.
                     and Johnson, Clifford V.},
    title         = {Universality in the Large {$N_c$}
                     Dynamics of Flavour:
                     Thermal Vs. Quantum Induced
                     Phase Transitions},
    journal       = {JHEP},
    volume        = {10},
    pages         = {058},
    year          = {2008},
    doi           = {10.1088/1126-6708/2008/10/058},
    eprint        = {0805.1950},
    archivePrefix = {arXiv},
    primaryClass  = {hep-th}
}

@article{KiritsisNittiPreau2020,
    author        = {Kiritsis, Elias and Nitti, Francesco
                     and Pr{\'e}au, Edwan},
    title         = {Holographic QFTs on
                     {$S^2\times S^2$},
                     Spontaneous Symmetry Breaking
                     and Efimov Saddle Points},
    journal       = {JHEP},
    volume        = {08},
    pages         = {138},
    year          = {2020},
    doi           = {10.1007/JHEP08(2020)138},
    eprint        = {2005.09054},
    archivePrefix = {arXiv},
    primaryClass  = {hep-th}
}

@article{Kobayashi2007,
    author        = {Kobayashi, Shinpei and Mateos, David
                     and Matsuura, Shunji and Myers, Robert C.
                     and Thomson, Rowan M.},
    title         = {Holographic phase transitions at finite baryon density},
    journal       = {JHEP},
    volume        = {02},
    pages         = {016},
    year          = {2007},
    doi           = {10.1088/1126-6708/2007/02/016},
    eprint        = {hep-th/0611099},
    archivePrefix = {arXiv}
}

@article{Gursoy2009,
    author = {G{\"u}rsoy, Umut and Kiritsis, Elias and
              Mazzanti, Liuba and Nitti, Francesco},
    title = {Holography and Thermodynamics of {5D} Dilaton-gravity},
    journal = {JHEP},
    volume = {05},
    pages = {033},
    year = {2009},
    doi = {10.1088/1126-6708/2009/05/033},
    eprint = {0812.0792},
    archivePrefix = {arXiv},
    primaryClass = {hep-th}
}

@article{Golubtsova2024,
    author = {Golubtsova, Anastasia and Nikolaev, Alexander
              and Podoinitsyn, Mikhail},
    title = {Holographic {RG} flows in a {3D} gauged
             supergravity at finite temperature},
    journal = {Phys. Rev. D},
    volume = {110},
    number = {6},
    pages = {066011},
    year = {2024},
    doi = {10.1103/PhysRevD.110.066011},
    eprint = {2405.06515},
    archivePrefix = {arXiv},
    primaryClass = {hep-th}
}

@article{Dzsaber2022Topology,
    author        = {Dzsaber, Sami and Zocco, Diego A. and McCollam, Alix
                     and Weickert, Franziska and McDonald, Ross
                     and Taupin, Mathieu and Eguchi, Gaku
                     and Yan, Xinlin and Prokofiev, Andrey
                     and Tang, Lucas M. K. and Vlaar, Bryan
                     and Winter, Laurel E. and Jaime, Marcelo
                     and Si, Qimiao and Paschen, Silke},
    title         = {Control of electronic topology in a strongly
                     correlated electron system},
    journal       = {Nature Communications},
    volume        = {13},
    pages         = {5729},
    year          = {2022},
    doi           = {10.1038/s41467-022-33369-8},
    eprint        = {1906.01182},
    archivePrefix = {arXiv},
    primaryClass  = {cond-mat.str-el}
}

@article{ColladayKostelecky1998,
    author        = {Colladay, Don and Kosteleck{\'y}, V. Alan},
    title         = {{Lorentz}-violating extension of the standard model},
    journal       = {Phys. Rev. D},
    volume        = {58},
    number        = {11},
    pages         = {116002},
    year          = {1998},
    doi           = {10.1103/PhysRevD.58.116002},
    eprint        = {hep-ph/9809521},
    archivePrefix = {arXiv}
}

@article{HWSMFermionTopology,
    author = {Ji, Xuanting and Li, Wen-Peng and Pan, Wen-Bin and Sun, Ya-Wen},
    title = {In preparation},
    year = {2026},
    eprint = {2701.XXXX},
    archivePrefix = {arXiv},
    primaryClass = {hep-th}
}
\bibliographystyle{JHEP}

\end{document}